\documentclass[10pt,a4paper]{article}
\usepackage{lmodern}
\usepackage{microtype}

\usepackage[margin=2.5cm]{geometry}

\usepackage{amsmath}
\allowdisplaybreaks
\usepackage{amssymb}
\usepackage{amsthm}
\newtheorem{theorem}{Theorem}[section]
\newtheorem{proposition}[theorem]{Proposition}
\newtheorem{lemma}[theorem]{Lemma}

\newtheorem{assumption}[theorem]{Assumption}
\theoremstyle{definition}
\newtheorem{example}[theorem]{Example}
\theoremstyle{remark}
\newtheorem{remark}[theorem]{Remark}
\numberwithin{equation}{section}
\numberwithin{figure}{section}
\numberwithin{table}{section}

\usepackage{bbm}
\usepackage{mathtools}

\usepackage{nicefrac}

\usepackage[round,authoryear]{natbib}
\usepackage{multibib}
\newcites{app}{Additional references}
\usepackage{xcolor}
\definecolor{wongblue}{RGB}{0,114,178}
\definecolor{wongred}{RGB}{213,94,0}
\usepackage[colorlinks,citecolor=wongblue,linkcolor=wongred,pdfencoding=auto]{hyperref}
\newcommand{\doi}[1]{doi: \href{https://doi.org/#1}{\nolinkurl{#1}}}
\usepackage{graphicx}

\usepackage{booktabs}
\usepackage{tablefootnote}
\usepackage{multirow}

\newcommand{\geo}{\mathrm{Geo}}

\newcommand{\var}{\mathrm{Var}}

\newcommand{\tvd}{\mathrm{TV}}
\newcommand{\wass}{\mathcal{W}}
\NewDocumentCommand{\lip}{o m}{%
  \IfNoValueTF{#1}
    {\|#2\|_{\mathrm{Lip}}}
    {\|#2\|_{\mathrm{Lip},#1}}%
}

\DeclareMathOperator{\argmin}{\mathrm{argmin}}
\newcommand{\cost}{\mathrm{Cost}}
\newcommand{\ineff}{\mathrm{Ineff}}
\newcommand{\bigO}{\mathcal{O}}
\newcommand{\diag}{\mathrm{diag}}

\usepackage{xcolor}

\usepackage[ruled,vlined,noend,linesnumbered]{algorithm2e}
    \SetCommentSty{textit}
    \DontPrintSemicolon

\title{Reliable tuning of unbiased Markov chain Monte Carlo}

\author{
  Tam\'as P. Papp\thanks{Department of Statistics and Data Science, National University of Singapore, Singapore. \texttt{t.papp@nus.edu.sg}}
  \and
  Sam Power\thanks{School of Mathematics, University of Bristol, UK. \texttt{sam.power@bristol.ac.uk}}
}

\begin{document}

\date{4 December 2026}
\maketitle

\begin{abstract}
    Unbiased Markov chain Monte Carlo methods based on coalescing couplings of Markov chains enable principled, parallel inference.
    Yet tuning them well can be difficult, and tuning them badly can be difficult to detect. 
    We address both of these practical difficulties. 
    Firstly, we provide a robust automatic tuning procedure for unbiased Markov chain Monte Carlo that adapts to a user-specified efficiency target. 
    Secondly, observing that standard estimators of the performance measures of unbiased Markov chain Monte Carlo tend to be overly optimistic, we enable reliable performance assessments by correcting this optimism using parametric models. 
    Across a range of benchmarks, we demonstrate that the proposed tuning results in unbiased estimators that are as efficient as stationary Markov chain Monte Carlo ones. 
    In challenging settings, the tuning outperforms prior heuristics by several orders of magnitude.
\end{abstract}

\section{Introduction} \label{sec:intro}

\subsection{Markov chain Monte Carlo}

Markov chain Monte Carlo (MCMC) is a predominant class of algorithms used to estimate high-dimensional integrals arising in statistics \citep{brooks2011handbook, craiu2026handbook} and other disciplines \citep{andrieu2003introduction, faulkner2024sampling}.
An MCMC algorithm targeting integrals $\mathbb{E}_\pi[f(X)]$ of test functions $f$ under a distribution $\pi$ proceeds by specifying a $\pi$-invariant Markov kernel $P$ and an initial distribution $\pi_0$. 
Initializing $X_0 \sim \pi_0,$ it then iteratively mutates this sample toward the equilibrium distribution $\pi$ according to $X_{t} \sim P(X_{t-1}, \cdot)$ for $t \ge 1$.
Averaging over the trajectory provides estimates 
$$f_{B, T} = \frac{1}{T} \sum_{t=B}^{B+T-1} f(X_{t})$$
that are asymptotically consistent as $T \to \infty$, but are biased for any finite $T$.
Accounting for this bias is crucial as it can otherwise mislead the inference, complicate downstream inferential tasks \citep[e.g.][]{jacob2017better} and limit the effectiveness of parallelization \citep{rosenthal2000parallel}.
Simultaneously, assessing the bias is notoriously difficult \citep[e.g.][]{roy2020convergence}.

\subsection{Unbiased Markov chain Monte Carlo}

\cite{jacob2020unbiased} eliminates the bias of MCMC estimates using a coupling construction \citep{glynn2014exact}. 
We here briefly introduce the latest iteration of this method; see \cite{atchade2026unbiased} for a gentler introduction.
Specify a ``time-lag" parameter $L \ge 1$ and a well-chosen joint Markov kernel $\bar P$ that is a coupling of the marginal kernels $(P, P).$ 
(That is, $\bar P((x,y), \cdot) \in \Gamma(P(x, \cdot), P(y, \cdot))$ for all $(x,y),$ where $\Gamma$ denotes the set of all couplings of two distributions.)
Then, simulate a pair $(X, Y)$ of Markov chains as follows
\begin{equation*}
    \begin{aligned}
        X_0 &\sim \pi_0, && X_t              \sim P(X_{t-1}, \cdot) \text{ for } 0 < t \le L, \\
        Y_0 &\sim \pi_0, && (X_{t+L}, Y_{t}) \sim \bar P((X_{t+L-1}, Y_{t-1}), \cdot) \text{ for } t \ge 1,
    \end{aligned}
\end{equation*}
and for $t\ge0$ form the ``single-term" estimator
\begin{equation} \label{eqn:singleterm}
    F_{L,t} 
    := f(X_t) + \Delta F_{L,t}, \quad \Delta F_{L,t}:= \sum_{i \ge 0} \left\{ f(X_{t+(i+1)L}) - f(Y_{t+iL}) \right\}.
\end{equation}
With the intuition of telescoping to stationarity, a formal interchange of expectation and summation suggests that $\mathbb{E}[F_{L,t}] = \mathbb{E}_\pi[f(X)],$ that is, the estimator $F_{L,t}$ is unbiased.

Practical implementation requires estimators $F_{L,t}$ that are computable in finite time.
To this end, one designs the joint kernel $\bar P$ such that the chains coalesce at a finite time $\tau = \inf \{ t \ge 0 : X_{t+L} = Y_t\}$.
This allows one to set $X_{t+L} = Y_t$ for $t\ge \tau$, which truncates the series $\Delta F_{L,t}$.
Coalescing kernels are available for a growing number of MCMC algorithms \citep{biswas2019estimating, heng2019unbiased, middleton2019unbiased, middleton2020unbiased, jacob2020unbiased, jacob2020smoothing, biswas2022coupling, nguyen2022many, papp2024scalable} and do result in unbiased estimators with a finite variance and cost \citep{jacob2020unbiased, middleton2020unbiased, douc2026solving}.

Not only is the removal of bias a technical triumph in its own right, but it also enables a range of further applications, including: unbiased Bayesian inference \citep{jacob2020unbiased}, modular inference using the cut distribution \citep{jacob2017better, jacob2020unbiased}, estimating functions of expectations \citep{wang2023unbiased}, fitting latent variable models \citep{ruiz2021unbiased}, and estimating the asymptotic variance of standard MCMC at parametric rates \citep{douc2026solving}.

\subsection{Practical concerns}

\cite{jacob2020unbiased} proposes to make better use of the simulated sample path using an unbiased time-average of $T\ge1$ single-term estimators
\begin{equation*}
    F_{L,B,T} 
    := \frac{1}{T}\sum_{t = B}^{B+T-1} F_{L,t} 
    =: \frac{1}{T} \sum_{t=B}^{B+T-1} f(X_{t}) + \Delta F_{L,B,T},
\end{equation*}
where the initial $B\ge0$ estimators are discarded as ``burn-in."
(See Appendix~\ref{app:compute-umcmc-estimators} for computation of the debiasing term $\Delta F_{L,B,T}$.)
This leads to a practical unbiased MCMC workflow: 
(i) specify the initialization $\pi_0$ and kernels $(P, \bar P)$; (ii) specify the tuning parameters $(L,B,T)$; (iii) generate multiple replicate unbiased estimators $F_{L,B,T}$, perhaps in parallel; (iv) perform inference based on averages of these replicates.

Performance is determined by the kernels $(P, \bar P)$ and the tuning parameters $(L, B, T)$.
The selection of $P$ is classical \citep{brooks2011handbook} and there is a growing literature studying the selection of $\bar P$ \citep{papp2024scalable, biswas2022coupling}.
Even with an effective kernel $\bar P$, however, the requirement of simulating an additional chain and the additional variance contributed by the debiasing term typically render unbiased MCMC less efficient than standard MCMC \citep{atchade2026unbiased,papp2026efficiency}.
The choice of tuning parameters $(L, B, T)$ is essential in controlling this inefficiency \citep{jacob2020unbiased,papp2026efficiency}. 
Yet this tuning has received comparatively little attention, with existing tuning heuristics lacking both robustness and performance guarantees, as we shall see.
To date, unbiased MCMC thus often requires careful and case-specific manual parameter tuning.

Quality of inference is assessed using estimated performance measures, such as the variance.
Here the truncation of the debiasing terms $\Delta F_{L,t}$ at the coalescence time $\tau$ proves a double-edged sword.
Although it enables finite-time computation, this truncation also introduces a downward skew that can lead to an underestimation of the variance: any contribution to the variance from coalescence times exceeding those sampled is never observed.
We term this ``truncation error".
Between tuning difficulties and truncation error, we thus risk not only using inefficient estimators, but also being unaware of this fact.

\subsection{Our contributions}

We provide two main contributions that address these difficulties and make unbiased MCMC both more efficient and more reliable:
\begin{itemize}
    \item We propose a principled automatic tuning method for unbiased MCMC (Section~\ref{sec:tuning}).
          The method is robust to the initialization, adapts to a user-specified efficiency tolerance, and consistently results in unbiased MCMC estimators that are nearly as efficient as stationary MCMC in our benchmarks (Figure~\ref{fig:real_data_summary}).
          In challenging settings, the method improves over prior tuning heuristics by up to $8\cdot 10^4\times$, that is, \emph{nearly five orders of magnitude}.
    \item We propose estimates of performance measures that correct for truncation error using parametric models (Section~\ref{sec:trunc-correction}).
          The corrected estimates need no additional simulation, remain accurate as the tuning parameters vary (Figure~\ref{fig:ar1_truncation_error}), and allow for reliable efficiency comparisons across tuning configurations (Figure~\ref{fig:experiments_dpmm}).
\end{itemize}
The remainder of the manuscript is organized as follows.
In Section~\ref{sec:prelim} we define relevant performance measures, and recall key bounds on performance measures that hold uniformly over Lipschitz test functions.
In Section~\ref{sec:trunc-correction} we develop estimators of performance measures that correct for truncation error.
In Section~\ref{sec:infinite-l} we derive large $L$ asymptotic results.
Based on the Lipschitz bounds and large $L$ asymptotics, in Section~\ref{sec:tuning} we develop new tuning guidelines and procedures.
In Section~\ref{sec:related_work} we review related work on the tuning and efficiency of unbiased MCMC.
In Section~\ref{sec:experiments} we comprehensively evaluate the proposed methods on both synthetic and real-data benchmarks.
In Section~\ref{sec:discussion} we conclude.
Code is available at \url{https://github.com/tamaspapp/llagcouplings}.

\paragraph{Notation.}

Let $[[n]]=\{1,\dots,n\}$.
Let $x_+ = \max(x, 0)$.
Denote the Lipschitz constant of function $f$ with respect to metric $d$ by $\lip[d]{f} = \sup\{ |f(x)-f(y)| / d(x,y): x \ne y\}$.
Denote by $\wass_{1,d}(\mu, \nu) = \sup \{ | \mathbb{E}_\mu[f(X)] - \mathbb{E}_\nu[f(Y)] | : \lip[d]{f} \le 1 \}$  the 1-Wasserstein distance between distributions $\mu,\nu$. 

\section{Preliminaries} \label{sec:prelim}

\subsection{Performance measures}

The inefficiency of unbiased estimators can be assessed through the product of expected cost and variance \citep{glynn1992asymptotic}:
\begin{equation*}
    \ineff(F_{L,B,T}) = \mathbb{E}[ \cost(F_{L,B,T}) ] \cdot \var(F_{L,B,T}).
\end{equation*}

We make the simplifying assumption that costs of calls to $P$ and $\bar P$ are constant.
We moreover fix $\cost(P) = 1$, to assess cost relative to a single call to $P$.
The cost of the unbiased estimator is thus:
\begin{equation} \label{eqn:cost_timeavg}
    \textup{Cost}(F_{L,B,T}) = L + \textup{Cost}(\bar P) \cdot \tau + \left[ B+T-1 - (L +\tau) \right]_+.
\end{equation}
Indeed, computing $F_{L,B,T}$ requires sampling $(X_t)_{t=0}^L$ using calls to $P$, sampling $(X_{t+L},Y_t)_{t=0}^{\tau}$ using calls to $\bar P$ until coalescence, and finally sampling $(X_t)_{t=\tau+L}^{B+T-1}$ using calls to $P$.
The proportion of time spent on the coupling is case-specific, though often $\cost(\bar P) \approx 2$.

The efficiency target for unbiased MCMC is the \emph{asymptotic variance} of standard MCMC:
\begin{equation*}
    \ineff(P, f) = \lim_{T \to \infty} T \cdot \var(f_{B,T}).
\end{equation*}
This target is feasible: $\lim_{T \to \infty} \ineff(F_{L,B,T}) = \ineff(P, f)$ under mild conditions \citep{jacob2020unbiased, douc2026solving}.
In practice, approaching the efficiency target requires controlling both cost and variance relative to a stationary ergodic average of length $T$.

\subsection{Lipschitz bounds} \label{sec:lipschitz}

Tuning guidelines should control efficiency for multiple test functions. 
Following \cite{papp2026efficiency}, we achieve such a control by bounding the magnitude of the debiasing term as: 
\begin{equation} \label{eqn:lipschitz-telescope-bound}
    |\Delta F_{L,t}| \le \lip[d]{f} \cdot \sum_{i \ge 0} d(X_{t + (i+1)L}, Y_{t + iL}),
\end{equation}
where $d$ is a metric.
This implies $\var(\Delta F_{L,t}) \le \lip[d]{f}^2 \cdot \mathbb{E}\big[ \big(\sum_{i \ge 0} d(X_{t + (i+1)L}, Y_{t + iL}) \big)^2 \big],$ a bound that uniformly controls the variance of unbiased MCMC estimators over all Lipschitz test functions.

We focus on the discrete metric $d(x,y) = \mathbbm{1}_{\{x \ne y\}}.$
The discrete metric has the advantage of being meaningful on any state space, whether continuous or discrete; it directly relates to the notion of coalescence that is central to the considered unbiased MCMC methodology; finally, it also results in particularly tractable bounds.
Under the discrete metric, $d(X_{t + L}, Y_{t}) = \mathbbm{1}_{\{\tau>t\}}$ and we have the bounds: 
\begin{equation*}
\begin{aligned}
    \var(\Delta F_{L,t}) &\le \lip[\mathbbm{1}]{f}^2 \cdot \mathbb{E}\big[ \lceil (\tau - t)_+ / L \rceil^2 \big], \\
    \var(f(X_{t+L}) - f(Y_t)) &\le \lip[\mathbbm{1}]{f}^2 \cdot \mathbb{P}( \tau > t), \\
    \var(f(X_t)) &\le \lip[\mathbbm{1}]{f}^2 \cdot \frac{1}{4},
\end{aligned}
\end{equation*}
the latter of which follows by Popoviciu's inequality.
These bounds allow us to devise in Section~\ref{sec:tuning} generic tuning criteria that rely only on statistics of the coalescence time.

\begin{remark} \label{rem:convergence}
    Using~\eqref{eqn:lipschitz-telescope-bound}, \cite{biswas2019estimating} show that one can control the Wasserstein distance between marginal $\pi_0 P^t$ and target $\pi$ as $\wass_{1,d}(\pi_0 P^t, \pi) \le \mathbb{E}\big[ \sum_{i \ge 0} d(X_{t + (i+1)L}, Y_{t + iL})\big].$
    When the metric $d$ is discrete, the bound is $\tvd(\pi_0 P^t, \pi) \le \mathbb{E}[\lceil (\tau - t)_+ / L \rceil]$.
    These bounds can be used to assess convergence of MCMC. 
    While not our main focus here, our tuning guideline for $L$ in Section~\ref{sec:tuning} can be extended to these convergence bounds.
    Extensions to higher-order Wasserstein distance bounds \citep{papp2025centered} are also possible.
\end{remark}

\section{Estimating performance measures} \label{sec:trunc-correction}

Reliably assessing the efficiency of unbiased MCMC requires accurate estimates of the moments of the estimators $F_{L,t}, F_{L,B,T}$; 
our tuning criteria of Section~\ref{sec:tuning} and the convergence assessment method of \cite{biswas2019estimating} require accurate estimates of moments of the Lipschitz bound~\eqref{eqn:lipschitz-telescope-bound}.

The problem is that the readily-available Monte Carlo estimates of these performance measures can be unreliable: each performance measure is an infinite telescoping series, but the Monte Carlo estimate misses the contribution from the tail of the series due to truncation at the largest coalescence time.
We term this effect ``truncation error". 
Example~\ref{ex:truncation} illustrates how truncation error can lead to substantial underestimation, mirroring the failure of naive Monte Carlo approaches to rare-event simulation \citep[][Chapter~VI]{asmussen2007stochastic}.

\begin{example} \label{ex:truncation}
    Consider $\mathbb{E}\big[ \lceil (\tau - t)_+ / L \rceil^2 \big] = \sum_{i \ge 0} (2i+1) \cdot \mathbb{P}(\tau > t + iL)$, and take $L=1$ for simplicity.
    An $R$-replicate Monte Carlo estimate of this series truncates near the $1-1/R$ quantile of the coalescence time $\tau$ with high probability.
    Unless $R$ is large enough, the estimate thus sets to zero a substantial part of the tail of the series, and thereby results in an underestimate.
    The slower that $\mathbb{P}(\tau > t)$ decays, the worse the issue: assuming that $\mathbb{P}(\tau > t) = \rho^t$, one needs on average $R\gtrsim \varepsilon^{-1} \cdot (1-\rho)^{-2}$ replicates to obtain non-zero estimates of any $\mathbb{E}\big[ (\tau - t)_+^2 \big] \le \varepsilon$.
\end{example}

We wish to avoid truncation error as it can lead to overconfident performance assessments.
We therefore propose to estimate performance measures involving infinite telescoping series by \emph{imputing} the truncated tail of the series using a parametric model. 
This approach has the advantage of not requiring the simulation of additional Markov chains.
Though many possible models could be considered, we here use parsimonious models of geometric decay. 
We find these to be rigid enough to extrapolate well beyond the range of the data, and sufficiently expressive to gracefully handle our experiments in Section~\ref{sec:experiments}.

Fixing notation, since we estimate telescoping series $\sum_{i\ge0} a_{t+iL}$ by imputing data for all times $\ge \mathfrak{T}$, we shall distinguish by $i^*_t := \lceil (\mathfrak{T} - t)_+ / L \rceil$ the index where the imputation begins, and by $t^* := t + i^*_t L$ the corresponding time-index.

\subsection{Estimating discrete-metric Lipschitz bounds} \label{sec:trunc-correction-lip}

We propose to estimate moments of the Lipschitz bound $\left\lceil (\tau-t)_+/L \right\rceil = \sum_{i \ge 0} \mathbbm{1}_{\{\tau > t+iL\}}$ by imputing the tail model $\mathbb{P}(\tau > t) \approx C \rho^t$ beyond a user-chosen threshold $t \ge \mathfrak{T}$:
\begin{align*}
\mathbb{E}\left[\left\lceil (\tau-t)_+/L \right\rceil\right] 
    &\approx 
    \widehat{\mathbb{E}}\left[ i^*_t \land \left\lceil (\tau-t)_+/L \right \rceil \right] 
    + C \cdot \frac{\rho^{t^*}}{1-\rho^L},\\
\mathbb{E}\left[\left\lceil (\tau-t)_+/L \right\rceil^2\right]
    &\approx 
    \widehat{\mathbb{E}} \left[ i^{*2}_t \land \left\lceil  (\tau-t)_+/L \right\rceil^2 \right]
    + C \cdot \frac{\rho^{t^*}}{1-\rho^L} \cdot \left(2 i^*_t + \frac{1+\rho^L}{1-\rho^L}\right).
\end{align*}
This avoids truncation error as the estimates are strictly positive for all $t\ge0$.
We derive these estimates in Appendix~\ref{app:geom-correction-lip}.

We fit parameters $(C, \rho)$ by maximum likelihood.
The choice of the threshold $\mathfrak{T}$ entails a bias--variance tradeoff, and is problem-specific.
We select the threshold using graphical diagnostics (see Appendix~\ref{app:diagnostics}), choosing the smallest candidate beyond which the fitted model agrees well with its empirical counterpart.
Alternative thresholds are cheap to assess since refitting requires no further simulation.

Automating the selection of the threshold is an interesting direction for further work.
While threshold selection methods developed for extreme value analysis \citep{belzile2026choosing} can be adapted to our setting, in preliminary testing we found a selection of these to be unreliable, particularly when the rate of decay of $\mathbb{P}(\tau > t)$ varied with $t$.

\subsection{Estimating variance of unbiased estimators} \label{sec:trunc-correction-var}

We consider estimating the variance of the single-term estimator $F_{L,t}$, whose debiasing term is $\Delta F_{L,t} = \sum_{i \ge 0} \Delta_{t+iL}$ with $\Delta_t := f(X_{t+L}) - f(Y_{t})$.
This requires estimating interaction terms.
We propose to model $\mathbb{E}[\Delta_t^2] \approx C_2 \rho_2^{2t}$, $\mathbb{E}[\Delta_t \Delta_{t+u}] \approx \sum_i w_i \lambda_i^u \mathbb{E}[\Delta_t^2]$ for $t \ge \mathfrak{T}, u \ge 0$, and to impute the variance component where these models are active.
The resulting estimate is:
\begin{equation*}
    \var(F_{L,t}) \approx \widehat{\var}(F_{L,t}) + \mathbb{E}[\Delta F_{L,t^*}^2] - \widehat{\mathbb{E}}[\Delta F_{L,t^*}^2],
\end{equation*}
where $\mathbb{E}[\Delta F_{L,t^*}^2] = \sum_i w_i \frac{1+\lambda_i^L}{1 - \lambda_i^L}\frac{C_2 \rho_2^{2t^*}}{1-\rho_2^{2L}}$ is closed-form and derived in Appendix~\ref{app:geom-correction-var-f}.

We estimate the variance of the time-averaged estimators analogously:
\begin{equation*}
    \var(F_{L,B,T}) \approx \widehat{\var}(F_{L,B,T}) + \mathbb{E} [ \Delta \bar F_{L,B,T}^2 ] - \widehat{\mathbb{E}} [ \Delta \bar F_{L,B,T}^2 ],
\end{equation*}
where $\Delta \bar F_{L,B,T} := \frac{1}{T}\sum_{t=B}^{B+T-1}\Delta F_{L,t^*}$.
We provide in Appendix~\ref{app:geom-correction-fast} efficient and exact algorithms for $\mathbb{E} [ \Delta \bar F_{L,B,T}^2]$.

These models are motivated by the perspective that the coupled process should reach a quasi-stationary steady-state \citep[e.g.][]{champagnat2016exponential}.
Quasi-stationarity indicates asymptotically geometric decay for $\mathbb{E}[\Delta_t^2]$ and asymptotic separability for $\mathbb{E}[\Delta_t \Delta_{t+u}]$, while the spectral decomposition of the joint kernel $\bar P$ motivates representing the interaction term as a mixture of geometric sequences.

We fit parameters $(C_2, \rho_2)$ by nonlinear least squares.
For the interaction terms, the following approach worked well in our experiments: fix a logarithmic grid of 40 rates\footnote{The constraint $\lambda_i \le \rho_2$ follows from the Cauchy--Schwarz inequality.} $\lambda_i \in [0.05, \rho_2]$, and fit weights $w\ge0$ to the pooled estimate $\sum_{t\ge\mathfrak{T}} \widehat{\mathbb{E}}[\Delta_t \Delta_{t+u}] \big/ \sum_{t\ge\mathfrak{T}} \widehat{\mathbb{E}}[\Delta_t^2] \approx \sum_i w_i \lambda_i^u$ under the constraint $\sum_i w_i = 1$ by non-negative linear least squares \citep{lawson1995linear}.
This results in sparse fits: typically 4--5 weights are nonzero in our experiments.
One can refine the rates $\lambda_i$ after the weights have been fitted, though we found this unnecessary in practice.
We check models by comparing fitted and empirical moments; see Appendix~\ref{app:diagnostics} for diagnostic plots.
We select the threshold $\mathfrak{T}$ based on these diagnostics, choosing the smallest that provides a reasonable fit.

\subsection{Estimating general Lipschitz bounds} \label{sec:trunc-correction-lip-general}

To estimate the first moment of the Lipschitz bound~\eqref{eqn:lipschitz-telescope-bound} without truncation error, we impute the tail model $\mathbb{E}[d(X_{t+L}, Y_t)] \approx C_1 \rho_1^t$ for $t \ge \mathfrak{T}$.
This yields the approximation:
\begin{equation*}
    \mathbb{E}\left[\sum_{i \ge 0} d(X_{t+(i+1)L}, Y_{t+iL})\right] \approx \widehat{\mathbb{E}} \left[\sum_{i=0}^{i^*-1} d(X_{t+(i+1)L}, Y_{t+iL})\right] + \frac{C_1 \rho_1^{t^*}}{1-\rho_1^L}.
\end{equation*}
Parameters $(C_1, \rho_1)$ can be fitted by nonlinear least squares.
Estimating the second moment requires modeling interaction terms, and can be done as in Section~\ref{sec:trunc-correction-var}.

\section{Large $L$ asymptotics} \label{sec:infinite-l}

The choice of lag parameter $L$ shapes the dynamics of the coupled chains and the form of the telescoping debiasing term $\Delta F_{L,t}$.
Prior work has observed substantial efficiency gains by increasing $L$ \citep[e.g.][]{biswas2019estimating,atchade2026unbiased}.
We formalize these empirical observations through large-$L$ asymptotic results. 
These justify choosing $L$ large and underpin the tuning guidelines in Section~\ref{sec:tuning}.

We first specify an appropriate asymptotic regime.
Let $(X_t^{(L)}, Y_t^{(L)})_{t \ge 0} := (X_{t+L}, Y_t)_{t \ge 0}$. 
As its tentative limit, define the process $(X_t^{(\infty)}, Y_t^{(\infty)})_{t \ge 0}$ initialized from some $\gamma_\infty \in \Gamma(\pi, \pi_0)$ and evolving according to the kernel $\bar P$.
To formalize this limit, we require the initial coupling to converge in total variation to $\gamma_\infty$ as $L\to\infty$.

\begin{assumption} \label{assmptn:joint-init-conv}
    There exists some $\gamma_\infty \in \Gamma(\pi, \pi_0)$ such that $\mathcal{L}(X_0^{(L)}, Y_0^{(L)}) \overset{\tvd}{\to} \gamma_\infty$ as $L \to \infty.$
\end{assumption}

Assumption~\ref{assmptn:joint-init-conv} completes the specification of the asymptotic regime, since the data-processing inequality guarantees the convergence of path measures $(X^{(L)}, Y^{(L)}) \overset{\tvd}{\to} (X^{(\infty)}, Y^{(\infty)})$ as $L\to\infty$. 
When $P$ is ergodic, Assumption~\ref{assmptn:joint-init-conv} is satisfied for independent initializations, for example.

We now define the coalescence time $\tau^{(L)} := \inf\big\{t \ge 0 : X_t^{(L)} = Y_t^{(L)} \big\}$ for $L\in \mathbb{N} \cup \{\infty\}$.
Our first result is that the distribution of the coalescence time stabilizes as $L \to \infty.$

\begin{theorem} \label{thm:meeting-infty}
    Under Assumption~\ref{assmptn:joint-init-conv}, we have $\tau^{(L)} \implies \tau^{(\infty)}$ as $L \to \infty$.
\end{theorem}

Our second result shows that the total variation distance convergence bound reduces to the usual coupling inequality of \cite{doeblin1938expose} as $L \to \infty,$
and that the corresponding bound on the variance of the debiasing term converges to the same limit. 

\begin{theorem}\label{thm:tvd-bound-infty}
    Consider Assumption~\ref{assmptn:joint-init-conv}.
    The following assertions hold:
    \begin{enumerate}
        \item[(i)] If $\lim_{L \to \infty}\mathbb{E}[\tau^{(L)} / L] = 0,$ then $\lim_{L \to \infty} \mathbb{E}\big[ \lceil (\tau^{(L)} - t)_+ /L \rceil\big] = \mathbb{P} \big( \tau^{(\infty)} > t \big).$
        \item[(ii)] If $\lim_{L \to \infty}\mathbb{E}[(\tau^{(L)} / L)^2] = 0,$ then $\lim_{L \to \infty} \mathbb{E}\big[ \lceil (\tau^{(L)} - t)_+ /L \rceil^2 \big] = \mathbb{P} \big( \tau^{(\infty)} > t \big).$
    \end{enumerate}
\end{theorem}

The assumptions of Theorem~\ref{thm:tvd-bound-infty} can be verified under the mild technical conditions of \citet[Theorem~17]{douc2026solving}, and in particular under suitable drift and minorization conditions that ensure that $\sup_{L \ge 1}\mathbb{E}[(\tau^{(L)})^2] < \infty$, see \citet[Section~2.3]{douc2026solving} for details.

A finer-grained perspective on the efficiency of the unbiased estimators can be obtained by considering the distribution of their debiasing terms.

\begin{theorem} \label{thm:debias-infty}
    Consider Assumption~\ref{assmptn:joint-init-conv}, let $\mathbb{P}(\tau^{(\infty)} < \infty) = 1,$ and let $f$ be bounded.
    Then,
    \begin{equation*}
        \Delta F_{L,t} \implies f(X_t^{(\infty)}) - f(Y_t^{(\infty)}) \text{ as } L \to\infty.
    \end{equation*}
\end{theorem}

Theorem~\ref{thm:debias-infty} indicates that a large $L$ collapses the debiasing term $\Delta F_{L,t}$ from an infinite series of correlated terms to a single term.
Thus, increasing $L$ reduces the variance of unbiased MCMC.

Increasing $L$ also improves robustness to truncation error. 
Indeed, we can see from Theorem~\ref{thm:debias-infty} that increasing $L$ reduces the influence of large coalescence times on the magnitude of $\Delta F_{L,t}$. 
Further evidence for improved robustness to truncation error is that increasing $L$ tightens the variance bound $\mathbb{E}\big[ \lceil (\tau^{(L)} - t)_+ /L \rceil^2 \big]$ toward the survivor $\mathbb{P} \big( \tau^{(L)} > t \big).$
This tightening underpins our tuning guideline for $L$ in Section~\ref{sec:tuning}.

Similar insight holds for the convergence bound $\mathbb{E}\big[ \lceil (\tau^{(L)} - t)_+ /L \rceil \big]$, which also tightens and becomes more robust to truncation error as $L$ increases.

\section{Tuning} \label{sec:tuning}

\subsection{Tuning criteria}

\paragraph{Parameter $L$.}

Increasing $L$ reduces variance and susceptibility to truncation error.
It thus makes sense to increase this parameter to the point of diminishing returns.
Based on the large $L$ asymptotics, we might stop when $\var(\Delta F_{L,t}) \le \var(f(X_{t+L}) - f(Y_t)) + \varepsilon_L$ uniformly over $t\ge0$, for a user-chosen tolerance $\varepsilon_L > 0$.
We make this criterion generic by substituting the bounds of Section~\ref{sec:lipschitz} over $\lip[\mathbbm{1}]{f}^2 \le 1$, resulting in:
\begin{equation} \label{eqn:tuning-criterion-L}
    \text{Choose $L$ such that} \enskip \mathbb{E}\left[ \lceil \tau^{(L)} /L \rceil^2 \right] - \mathbb{P}(\tau^{(L)}>0) \le \varepsilon_L.
\end{equation}

\paragraph{Parameter $B$.}

Increasing $B$ reduces the variance of the unbiased estimator.
Choosing $B$ such that $\var(\Delta F_{L,t}) \le \varepsilon_B \cdot \var(f(X_t))$ for all $t \ge B$ would control any additional variance incurred from the removal of bias, but would result in an $f$-specific guideline.
We obtain a generic criterion by substituting the bounds of Section~\ref{sec:lipschitz} over $\lip[\mathbbm{1}]{f}^2 \le 1$:
\begin{equation} \label{eqn:tuning-criterion-B}
    \text{Choose $B$ such that} \enskip \mathbb{E}\left[ \lceil (\tau^{(L)} - B)_+/L \rceil^2 \right] \le \frac{\varepsilon_B}{4}.
\end{equation}

\paragraph{Parameter $T$.}

Increasing $T$ reduces variance and amortizes the additional cost of sampling the auxiliary chain.
We control cost by choosing $T$ such that $\mathbb{E}[\cost(F_{L,B,T})] \le (1+\varepsilon_T) \cdot T$; variance is controlled by choice of $B$.
Expecting the third term of the cost~\eqref{eqn:cost_timeavg} to be positive with high probability, we suggest the criterion:
\begin{equation} \label{eqn:tuning-criterion-T}
     \text{Choose} \enskip T \ge \frac{1}{\varepsilon_T} \cdot \Big[ B + (\cost(\bar P)-1) \cdot \mathbb{E}[\tau^{(L)}] \Big].
\end{equation}

\subsection{Tuning procedure} \label{sec:tuning_procedure}

We propose to target the following criteria that merge~\eqref{eqn:tuning-criterion-L},~\eqref{eqn:tuning-criterion-B},~\eqref{eqn:tuning-criterion-T} and depend on tuning parameters $\varepsilon_L,\varepsilon_T > 0$:
\begin{itemize}
    \item[(i)] Set $B=L$ such that $\mathbb{E}\left[ \lceil (\tau^{(L)} - L)_+ / L \rceil^2 \right] \le \frac{\varepsilon_L}{4}$.
    \item[(ii)] Set $T = \left\lceil \frac{1}{\varepsilon_T} \cdot \big[ L + (\cost(\bar P)-1) \cdot\mathbb{E}[\tau^{(L)}]\big] \right\rceil.$
\end{itemize}
The intent is to reach $(1+\varepsilon_L) \cdot (1+ \varepsilon_T) \times$ the inefficiency of standard MCMC.
The setting of $T$ closely controls cost to within a factor of $(1+\varepsilon_T)$. 
With the caveat that it involves comparing possibly loose variance bounds and omitting the correlation between the leading and debiasing terms of the unbiased estimator, the setting of $B=L$ aims to control variance to within a factor of $(1+\varepsilon_L)$. 
Caveats notwithstanding, we often outperform this efficiency target in Section~\ref{sec:experiments}.

To find $L$, we propose to use a fixed-point solver that iteratively refines an initial guess $L_0$ using an approximation of the recursion:
\begin{equation} \label{eqn:fp_iter_tuning}
    L_{i} = \min\left\{ t \ge 1: \mathbb{E}\left[ \lceil (\tau^{(L_{i-1})} - t)_+ / L_{i-1} \rceil^2 \right] \le \frac{\varepsilon_L}{4} \right\}.
\end{equation}
For each iteration $i \in [[I]]$, we sample $N$ i.i.d. draws $\tau^{(L_{i-1})}_{1:N}$ and we replace the expectation in~\eqref{eqn:fp_iter_tuning} by its empirical average.
Discarding the first $I_0$ iterations as burn-in, we post-process the output to obtain the solution $L = \max \{\bar L, \tilde L \}$, as discussed below.
We then set $T$ based on estimates of $\cost(\bar P)$ and $\mathbb{E}[\tau^{(L)}]$.

The first candidate $\bar L = \lceil\frac{1}{I-I_0}\sum_{i=I_0+1}^{I} L_i \rceil$ is the average solution path.
This stabilizes the oscillations of the iterations, and is inspired by Polyak-Ruppert averaging.
The second candidate $\tilde L$ is based on a check against tuning criterion~(i): pooling the coalescence times $(\tau^{(L_{i})}_{1:N})_{i=I_0}^{I-1}$, we set $\tilde L$ as the solution of a single iteration of~\eqref{eqn:fp_iter_tuning} initialized at $\bar L$.
This serves to guard against the potential underestimation of $L$ due to truncation error.

This stochastic approximation \citep{robbins1951stochastic} procedure converges rapidly to the neighborhood of a solution to $(i)$: across Section~\ref{sec:experiments}, convergence is in at most 2 iterations.
We find the procedure to be robust to truncation error, even without explicitly correcting for it as in Section~\ref{sec:trunc-correction}.
We nevertheless recommend checking for truncation error as part of a post-hoc sensitivity analysis, particularly when selecting $\tilde L$.

The choice of hyperparameters is discussed in Section~\ref{sec:tuning_hyperparam}.

\subsection{Post-hoc refinement} \label{sec:tuning_posthoc}

Starting from the output $(X_{0: (B+T-1) \lor(\tau+L)}, Y_{0:\tau})$ of a run with fixed parameters $(L, B, T)$, we can compute all of the time-averaged estimators $(F_{B:M})_{B=0}^M$, where $M:=B+T-1$ and $F_{B:M} := \frac{1}{M-B+1} \sum_{t=B}^M F_{L,t}$.
This allows us to tune the parameters to each specific test function $f$ post-hoc, by directly minimizing the sample variance
\begin{equation} \label{eqn:select-B-posthoc}
    B_f = \argmin_{B \in \{0,\dots,M\}} \widehat{\var}(F_{B:M}).
\end{equation}
However, care must be taken to retain the unbiasedness of the estimate $F_{B_f:M}$.

We propose to obtain low-variance unbiased estimators by cross-fitting: having sampled $R$ independent replicates, we set the burn-in $B_{f,i}$ for each replicate $i \in [[R]]$ by minimizing the sample variance of replicates $[[R]] \setminus \{i\}$.
This returns exchangeable unbiased estimators and has a $\Theta(R \cdot M)$ cost of implementation.

We propose to use this post-processing step after the tuning procedure of Section~\ref{sec:tuning_procedure}.
Since this entails a large lag $L$, which limits the effect of truncation error, we can expect the values of $B_{f,i}$ obtained based on the sample variance to be reliable.
Alternatively, one could use the variance estimates of Section~\ref{sec:trunc-correction}, though additional care would be needed to preserve unbiasedness.

\subsection{Hyperparameter settings} \label{sec:tuning_hyperparam}

Parameters $\varepsilon_L, \varepsilon_T$ should be chosen according to the desired efficiency level, with smaller values improving efficiency but increasing cost.
We recommend choosing $\varepsilon_L, \varepsilon_T \in (0,1)$.

Parameter $L_0$ determines how quickly the fixed-point solver converges.
Based on the close relation between criterion~(i) and the convergence bound of \cite{biswas2019estimating} (see Remark~\ref{rem:convergence}), we recommend setting $L_0$ as an estimate of the $\frac{\varepsilon_L}{4}$ total variation mixing time of the marginal MCMC algorithm.
The solver is nevertheless robust to initialization: even with the naive choice $L_0 = 1$ it converges in~2 iterations in our experiments.

Parameter $N$ determines the error of the iterate~\eqref{eqn:fp_iter_tuning}.
A simple rule of thumb is to choose $N \gtrsim 4/\varepsilon_L$.
Parameter $I$ determines the length of trace $(L_i)_{i=0}^I$ used to assess convergence and to set tuning parameters.
We recommend increasing $I$ until the trace has converged and the variance of the path average is controlled.
The product $NI$ determines the budget of the tuning runs, and should be weighed against the budget available for subsequent inference runs.
The burn-in $I_0$ can be set by monitoring the trace $(L_i)_{i=0}^I$.

In our experiments we default to $\varepsilon_L = \varepsilon_T = 0.2$, targeting approximately $1.5\times$ the inefficiency of stationary MCMC. 
We set $N=100, I=50$ such that with $10{,}000$ inference replicates approximately $10\%$ of the overall computing budget is spent on tuning.

\section{Related work} \label{sec:related_work}

\paragraph{Tuning guidelines.}

\cite{jacob2020unbiased} considers only $L=1$ and proposes choosing $B$ as a large quantile of $\tau^{(1)}$ and $T$ as a multiple of $B$.
The guideline of \cite{atchade2026unbiased,douc2026solving} is similar but redefines $L=B$.
While simple and generic, these guidelines do not come with performance guarantees and, as we shall see, are sensitive to the initialization.

\cite{vanetti2020discussion} proposes choosing $T = L$ and a large $L$, but does not discuss the choice of $(B, L)$ in terms of performance measures.
\cite{vandenboom2022unbiased} mentions the possibility of tuning $B$ by minimizing the sample variance, but considers only full-sample variance minimization, which biases the inference.

\paragraph{Efficiency bounds.}

Finite variance of unbiased MCMC is shown for geometrically ergodic kernels in \cite{jacob2020unbiased} and for polynomially ergodic kernels in \cite{middleton2020unbiased,douc2026solving}.
While these results demonstrate the feasibility of unbiased MCMC under mild conditions, they are primarily qualitative as the considered variance bounds are rather loose.
The prior lack of quantitative performance guarantees may have hindered the development of principled tuning guidelines.

In the companion paper \cite{papp2026efficiency} we provide sharp bounds on the variance and cost of unbiased MCMC under contractivity conditions.
While restricted to geometrically ergodic kernels, the results allow for a precise quantitative investigation into the efficiency of unbiased MCMC, including how to set $(L,B,T)$ to approach the performance of stationary MCMC.
The present manuscript is a methodological dual to this theoretical contribution: we provide generally applicable tuning guidelines based on the same underlying Lipschitz bounds, but without requiring contractivity.
The parametric models used by our truncation-corrected performance estimates align with the geometric behavior obtained under contractivity.

\section{Experiments} \label{sec:experiments}

We comprehensively evaluate the proposed methodology on both synthetic and real-data experiments.
In particular, we investigate the following claims: (i) the proposed tuning method of Section~\ref{sec:tuning} is robust and results in efficient estimators in a variety of settings; (ii) the efficiency improvements obtained through tuning outweigh the additional cost of tuning runs; (iii) the proposed performance measure estimates of Section~\ref{sec:trunc-correction} correct for truncation error and allow for a reliable comparison of the efficiency of unbiased MCMC across different values of the tuning parameters.

\paragraph{Setup.}

For parity with our tuning method, the heuristics of \cite{jacob2020unbiased,atchade2026unbiased} correspond to setting $B$ as the $(1-\varepsilon_L / 4)$ quantile of $\tau^{(1)}$ estimated from $N I$ replicates, then setting $T = \lceil B / \varepsilon_T \rceil$.
Default tuning parameters are $(\varepsilon_L,\varepsilon_T) = (0.2, 0.2)$ and $(N, I, I_0) = (100, 50, 2)$.
The proposed tuning method is initialized with $L_0=1$ to demonstrate its robustness.
Unless specified otherwise, inference is performed using $10{,}000$ replicate unbiased estimators after tuning, such that the tuning phase is approximately $10\%$ of the computing budget for all tuning methods.
For the stationary MCMC baseline, the asymptotic variance is computed using a parallel-chain version of the initial monotone sequence estimator \citep{geyer1992practical} with globally-centered autocovariance estimates \citep{agarwal2022globally}, based on several long chains.

\subsection{Synthetic experiments}

We consider experiments with a reflection-maximal coupling of univariate AR(1) processes with transition kernels $P(x,\cdot) = \mathcal{N}(\rho\cdot x, 1-\rho^2)$.
The experiment parameters are the autocorrelation $\rho$, the Gaussian initial distribution $\pi_0$ (allowed to be degenerate), and the multivariate Gaussian initial coupling of $(X_L, Y_0)$ with correlation $\rho_0$.
The test function is the identity.
This setting allows for a precise investigation into the behavior of unbiased MCMC, since ground truth performance measures are tractable (see Appendix~\ref{app:ar1}).

\begin{figure}[tb]
    \centering
    \includegraphics[width=\textwidth]{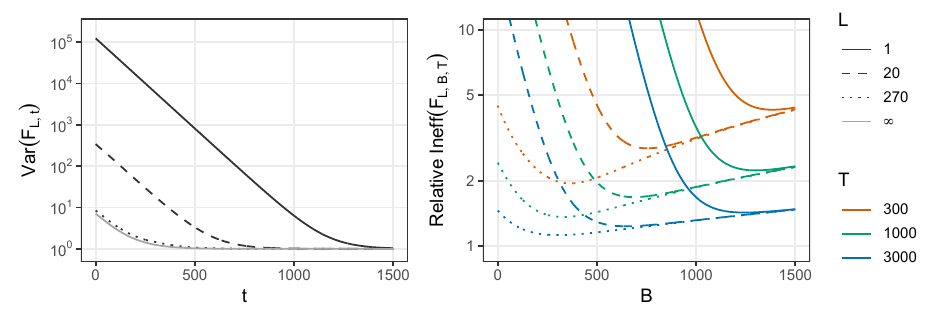}
    \caption{Variance of the single-term unbiased estimators $F_{L,t}$ and inefficiency of the time-averaged unbiased estimators $F_{L,B,T}$, in the AR(1) setting with $(\rho, \pi_0, \rho_0) = (0.99, \mathcal{N}(0, 3),0)$.}
    \label{fig:ar1_roles_of_parameters}
\end{figure}

\paragraph{Parameters $(L,B,T)$.}

In Figure~\ref{fig:ar1_roles_of_parameters} we investigate the roles of the tuning parameters $(L,B,T)$.
We see that increasing $L$ reduces the variance of the single-term estimators, commensurately improving the efficiency of the time-averaged estimators.
Increasing $B$ decreases variance but increases cost; optimal efficiency is reached at an intermediate value.
Increasing $T$ improves efficiency, reducing variance faster than increasing cost.
The most important parameter interaction is that between $(B, L)$: efficiency is highly sensitive to the choice of $B$ unless $L$ is chosen appropriately large.
This reinforces the rationale behind our tuning guidelines of Section~\ref{sec:tuning}.

\begin{figure}[tb]
    \centering
    \includegraphics[width=\textwidth]{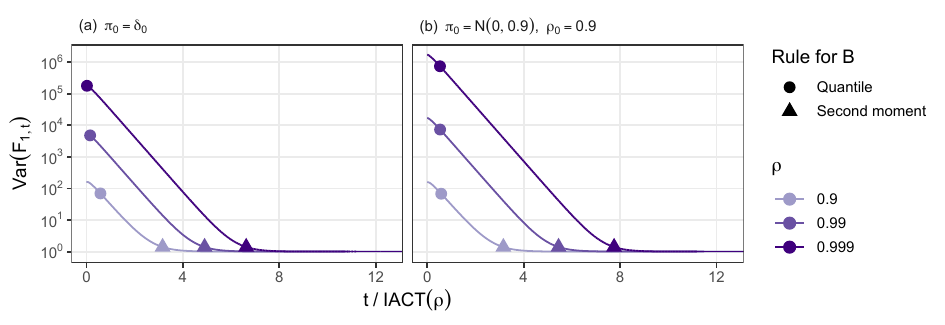}
    \caption{Variance of the single-term unbiased estimator $F_{1,t}$, in the AR(1) setting.
    With the proposed second-moment rule~\eqref{eqn:tuning-criterion-B} (triangles) $\var(F_{1,t}) \le 1.41$ for all $t\ge B$ throughout.
    With the quantile rule of \cite{jacob2020unbiased} (circles), the variance diverges as the mixing worsens.
    The tuning rules use $\varepsilon_B = 0.2$.}
    \label{fig:ar1_init_sensitivity}
\end{figure}

\paragraph{Sensitivity to initialization.}

In Figure~\ref{fig:ar1_init_sensitivity} we investigate the sensitivity of tuning guidelines to initialization.
We see that the $L = 1$ quantile-based rules of \cite{jacob2020unbiased,atchade2026unbiased} are sensitive to initialization: initializing at a point-mass or from positively correlated initializations causes many chains to coalesce early, resulting in highly optimistic choices of $B$ that inflate variance.
Concerningly, these rules become increasingly optimistic the slower the chains mix.
In contrast, the proposed tuning rule~\eqref{eqn:tuning-criterion-B} is insensitive to initialization and effectively controls the variance across all settings.

\begin{figure}[tb]
    \centering
    \includegraphics[width=\textwidth]{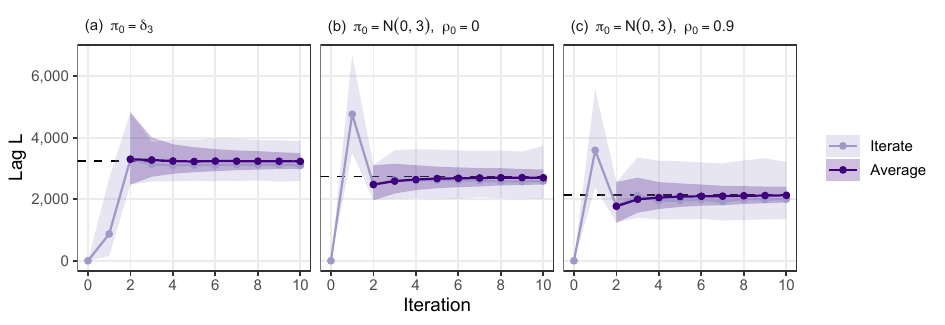}
    \caption{Illustration of proposed fixed-point solver of Section~\ref{sec:tuning}, in the AR(1) setting. 
    We display the median and 10--90\% quantile bands of the solution path, from 1{,}000 runs.}
    \label{fig:ar1_fp_solver}
\end{figure}

\paragraph{Fixed-point solver.}

In Figure~\ref{fig:ar1_fp_solver} we investigate the performance of the proposed fixed-point solver of Section~\ref{sec:tuning}.
We fix $(N, I) = (100, 10)$, we deliberately initialize the solver from $L_0 = 1$ to provide a challenging setting, and we consider $(\pi_0, \rho_0) \in \{ \delta_3, \mathcal{N}(0,3) \} \times\{0, 0.9\}$ and $\rho = 0.999$; results for $\rho=0.99$ are analogous.
The solver converges to a neighborhood of the solution in at most two iterations and averaging the solution path effectively reduces variance in all settings.

\begin{figure}[tb]
    \centering
    \includegraphics[width=\textwidth]{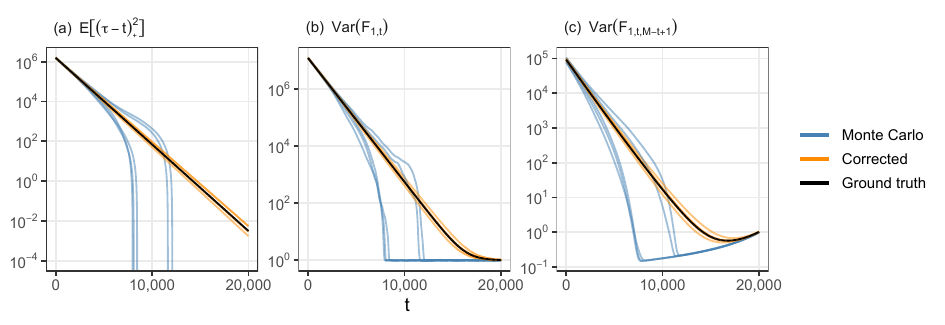}
    \caption{Truncation error in the AR(1) setting with $(\rho, \pi_0, \rho_0) = (0.999, \mathcal{N}(0, 3),  0)$ and $L=1$.
    For both the estimates of Section~\ref{sec:trunc-correction} (with threshold $\mathfrak{T} = 1{,}500$) and the corresponding Monte Carlo estimates, we display five estimated curves based on $10{,}000$ replicates each.}
    \label{fig:ar1_truncation_error}
\end{figure}

\paragraph{Truncation error.}

In Figure~\ref{fig:ar1_truncation_error} we illustrate how truncation error can cause Monte Carlo estimates to substantially underestimate performance measures, even when the number of replicates is large.
Meanwhile, the proposed estimators of Section~\ref{sec:trunc-correction} concentrate around the ground truth.

\subsection{Real-data experiments}

We benchmark the tuning guidelines on Bayesian inference problems, including regression, clustering, and variable selection tasks. 
We consider 10~configurations in total.
The test functions are deliberately selected to provide challenging settings.
Full details on the considered models, data, algorithms, and couplings are in Appendix~\ref{app:experiments}.

\paragraph{Probit regression.}

We fit a probit regression model to the notoriously challenging Sonar dataset \citep{sejnowski1988sonar} ($n=208$ observations, $d=61$ parameters).
We sample using a Metropolis-adjusted Langevin algorithm \citep[MALA;][]{besag1994comments} robustified by step size randomization \citep{grazzi2026randomized}, and the data augmentation Gibbs sampler of \cite{albert1993bayesian}.
We initialize from the posterior mode, and from the Laplace approximation.
The test function is the regression coefficient with highest integrated autocorrelation time, identified for each sampler by preliminary runs.

\paragraph{Large-scale Poisson regression.}

We fit a Poisson regression model to a large-scale insurance claims dataset of \cite{charpentier2014computational} ($n=678{,}013$, $d=9$) using a state-of-the-art exact MCMC algorithm for tall data, based on mini-batching \citep{prado2026metropolis}.
We initialize from the posterior mode, and from the Laplace approximation.
The test function is the intercept.

\paragraph{Variable selection.}

We consider Bayesian variable selection for linear regression on the protein activity dataset of \cite{clyde1998protein} ($n=96$, $d=88$).
We sample using the locally-informed Metropolis--Hastings algorithm ``LIT-MH-2" of \cite{zhou2022dimension}.
We initialize from the posterior mode containing all variables with posterior inclusion probability (PIP) above $50\%$, and from the prior.
The test function is the inclusion indicator for a covariate with a relatively uncertain PIP of 67\%.
When initializing from the mode, $100{,}000$ inference replicates are simulated for the tunings of \cite{jacob2020unbiased,atchade2026unbiased} to limit the effects of truncation error.

\paragraph{Dirichlet process mixture model.}

We cluster a subset of the single-cell RNA sequencing dataset of \citet{zeisel2015cell} ($n=200$, $d=50$) using a Dirichlet process mixture model (DPMM), mirroring \citet[Section~5]{nguyen2022many}.
We sample using the direct assignment Gibbs sampler of \cite{maceachern1994estimating}, see also \citet[Algorithm~3]{neal2000markov}.
We initialize from a single cluster, and from the Chinese Restaurant Process prior.
The test function is the proportion of points in the largest cluster.

\subsubsection{Summary}

\begin{figure}[tb]
    \centering
    \includegraphics[width=\textwidth]{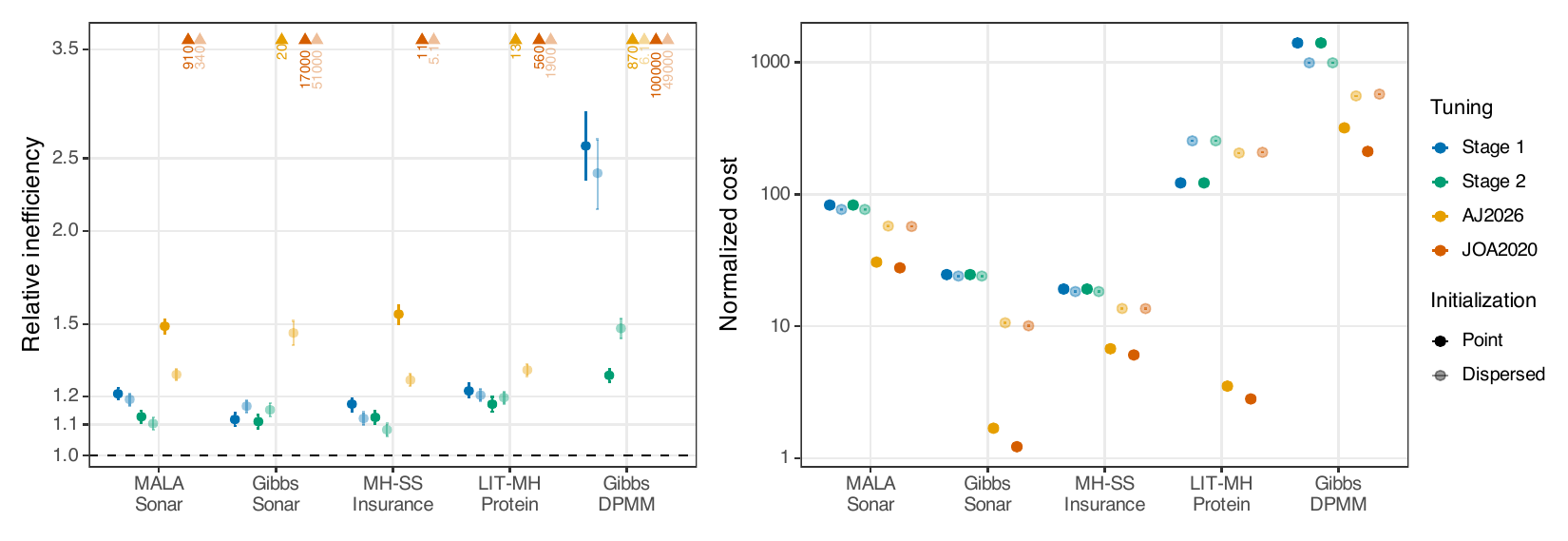}
    \caption{Synthesis of real-data experiments of Section~\ref{sec:experiments}.
    ``Stage 1" refers to the tuning procedure of Section~\ref{sec:tuning_procedure}, and ``Stage 2" refers to the post-hoc optimization of Section~\ref{sec:tuning_posthoc}.
    Inefficiency is relative to asymptotic variance, and cost is normalized by integrated autocorrelation time.
    Point estimates inside the range are displayed with 80\% confidence intervals; values outside the range are rounded to two significant figures.}
    \label{fig:real_data_summary}
\end{figure}

Figure~\ref{fig:real_data_summary} summarizes the results of our benchmark.
Appendix~\ref{app:experiments} provides a more comprehensive table of results. 
We see that the proposed tuning guidelines are robust and result in unbiased MCMC estimators that are nearly as efficient as stationary MCMC, while previous tuning guidelines are less effective and are sensitive to the initialization.

Moving from the tuning of \cite{jacob2020unbiased} to that of \cite{atchade2026unbiased}, we see that increasing $L$ to a value larger than one provides large improvements in efficiency.
Moving from the tuning of \cite{atchade2026unbiased} to our first-stage tuning (Section~\ref{sec:tuning_procedure}), we see that choosing $B$ to control variance and $T$ to amortize cost provides robustness to the initialization and further increases efficiency.
Our first-stage tuning already provides highly efficient unbiased estimators in most settings, to within about $20\%$ of the efficiency of stationary MCMC. 
In challenging scenarios, our second-stage tuning (Section~\ref{sec:tuning_posthoc}) is within about $50\%$ of the efficiency target.
While our tuning tends to result in more costly estimators, the increase in cost is moderate and is outweighed by the corresponding reduction in variance.
The resulting robustness to initialization readily justifies the roughly $10\%$ overhead of our tuning method.

\subsubsection{Dirichlet process mixture model} \label{sec:experiments_dpmm}

\begin{figure}[tb]
    \centering
    \includegraphics[width=\textwidth]{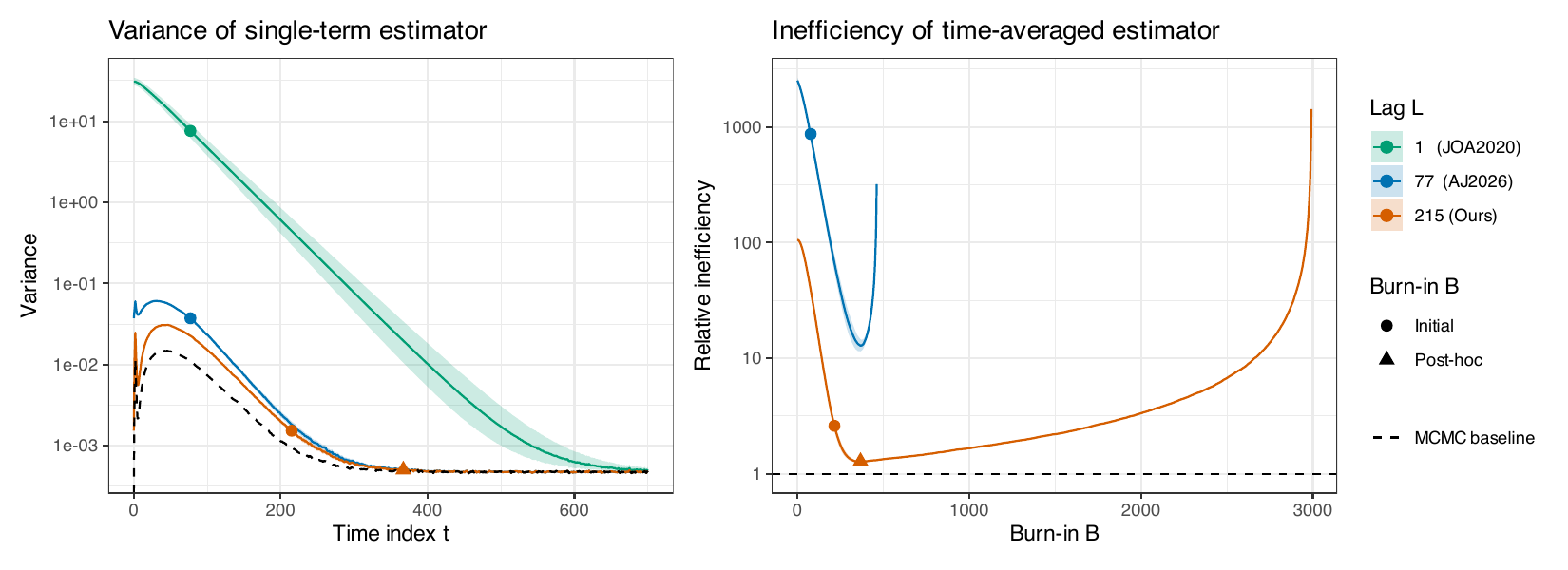}
    \caption{Results for the DPMM experiment, initializing from a single cluster.
    Point estimates are displayed with 80\% confidence intervals.
    The variance estimates are truncation-corrected as in Section~\ref{sec:trunc-correction}, with thresholds $\mathfrak{T} = (50, 100, 100)$ in increasing order of the lag $L = (1, 77, 215)$.} 
    \label{fig:experiments_dpmm}
\end{figure}

We perform a more detailed investigation of the DPMM setting.
This is an appealing setting for unbiased MCMC, as the combinatorial nature of the state-space makes convergence of standard MCMC difficult to assess.
Yet it is also the most challenging for all tuning methods.

Figure~\ref{fig:experiments_dpmm} (left) contrasts the variance $\var(F_{L,t})$ of the single-term unbiased estimator against the marginal variance $\var(f(X_t))$.
We see that the marginal variance is initially very large, which correspondingly inflates the variance of the unbiased MCMC estimators. 
Figure~\ref{fig:experiments_dpmm} (right) shows that this causes the time-averaged estimator $F_{L,B,T}$ to be sensitive to the burn-in $B$, even when $L$ is large; standard MCMC estimators would face similar issues.
Since here a particularly careful choice of $B$ must be made, only our second-stage tuning comes within 50\% of the ideal efficiency target.
The efficiency gains compared to prior tuning guidelines are particularly striking here: for the single-cluster initialization, our second-stage tuning is more efficient by approximately 3--5 orders of magnitude.

We highlight that the comparison of Figure~\ref{fig:experiments_dpmm} would not have been possible without the estimators of Section~\ref{sec:trunc-correction}.
Whereas the Monte Carlo estimate of $\var(F_{1,t})$ would have truncated and resulted in the underestimate $5\cdot 10^{-4}$ at the largest coalescence time $t = \tau_{\max} = 379,$ the proposed estimators reveal that the ground truth is in fact orders of magnitude larger.

\section{Discussion} \label{sec:discussion}

We have provided an automatic tuning procedure for unbiased MCMC and careful estimators of the performance measures of unbiased MCMC.
The proposals enable the routine use of unbiased MCMC, perform robustly across settings, and improve upon baselines substantially.

Both theoretically \citep{papp2026efficiency} and empirically \citep{atchade2026unbiased}, unbiased MCMC requires a sufficiently large budget per estimator in order to approach the efficiency of stationary MCMC.
The proposed tuning guidelines automatically set an appropriate budget to each setting at hand.
The alternative of tuning based on a fixed, limited budget risks producing inefficient estimators, see for instance \citet[][Section~6]{vandenboom2022unbiased}.

The simple strategy of using independent tuning and inference replicates worked well in our experiments.
One could nevertheless improve sample-efficiency through various recycling strategies, such as reusing existing sample paths when increasing $L$ or $T$, or performing inference by reusing the output of tuning replicates.

Many practical MCMC algorithms are geometrically ergodic. 
The estimators of Section~\ref{sec:trunc-correction} and the experiments of Section~\ref{sec:experiments} thus focused on geometric ergodicity.
Unbiased MCMC can also be applied to polynomially ergodic algorithms \citep{middleton2020unbiased,douc2026solving}, to which the tuning criteria of Section~\ref{sec:tuning} still apply, and to which the estimators of Section~\ref{sec:trunc-correction} could be extended.
However, in contrast to the geometric setting where the performance of well-tuned unbiased MCMC mirrors that of well-tuned standard MCMC \citep{papp2026efficiency}, the tuning criteria suggest that a performance gap may arise between unbiased and standard MCMC in the polynomial setting. 
We aim to investigate this conjecture in future work.

\section*{Acknowledgments}

Part of the material in this paper extends Chapter~4 of the PhD thesis of TPP \citep{papp2025methodology}. 
TPP was supported by Singapore MOE AcRF Tier 2 grants MOE-T2EP20123-0010 and MOE-T2EP20223-0011 and is grateful to Chris Sherlock for supervision during the thesis and to Jonathan Tawn for useful discussions.
Publicly available large language models were used to assist with numerical implementation and editing.
The authors take full responsibility for the contents of the manuscript.

\bibliographystyle{abbrvnat-nourl}
\bibliography{References}

\appendix

\section{Computing the unbiased estimators} \label{app:compute-umcmc-estimators}

Recall that the single-term unbiased estimator $F_{L,t} = f(X_t) + \Delta F_{L,t}$ uses the debiasing term $\Delta F_{L,t} = \sum_{i \ge 0} \Delta_{t+iL},$ where $ \Delta_{t} =f(X_{t+L}) - f(Y_t)$.
Recall also that $\Delta_t = 0$ for all $t \ge \tau.$ 

The time-averaged estimator is $F_{L,B,T} = \frac{1}{T} \sum_{t=B}^{B+T-1} F_{L,t} =: \frac{1}{T} \sum_{t=B}^{B+T-1}f(X_t) + \Delta F_{L,B,T},$ with debiasing term $\Delta F_{L,B,T} := \frac{1}{T} \sum_{t=B}^{B+T-1} \Delta F_{L,t}$.
This debiasing term also has the alternative expression:
\begin{equation} \label{eqn:debias-term-timeavg}
\begin{gathered}
    \Delta F_{L,B,T} = \frac{1}{T} \sum_{t = B}^{\tau - 1} w(t) \cdot \Delta_{t}, \\
    w(t) = \left\lfloor (t - B) / L \right\rfloor - \left\lceil (t + 1 -B- T)_+/ L \right\rceil + 1.
\end{gathered}
\end{equation}
This follows by carefully counting the appearance of each term $\Delta_{t}$ \citep[e.g.][]{douc2026solving}.

The availability of two expressions for $\Delta F_{L,B,T}$ provides us with some nice flexibility.
When we are interested in the value at a single index $(B,T)$, we can use the $\bigO((\tau-B)_+)$ formula~\eqref{eqn:debias-term-timeavg} that can also be accumulated online.
When we are interested in the entire sequence $(\Delta F_{L,B,M-B+1})_{B=0}^M$, we can first compute the sequence $(\Delta F_{L,t})_{t=0}^M$ using an $\bigO(\tau)$ $L$-strided suffix sum, and then turn this into $(\Delta F_{L,B,M-B+1})_{B=0}^M$ using an $\bigO(\tau \land M)$ suffix sum.

\section{Proofs for Section~\ref{sec:infinite-l}} \label{app:infinite-l}

\begin{proof}[Proof of Theorem~\ref{thm:meeting-infty}]
    Let $\gamma_L := \mathcal{L}(X_0^{(L)}, Y_0^{(L)})$.
    Since the function $f(x,y) = \mathbbm{1}_{\{x \ne y\}}$ is $\tvd$-class, it holds that
    \begin{equation*}
        \left| \mathbb{P}(\tau^{(L)} > t) - \mathbb{P}(\tau^{(\infty)} > t) \right| \le \tvd(\gamma_L \bar P^t, \gamma_\infty \bar P^t) \le \tvd(\gamma_L, \gamma_\infty),
    \end{equation*}
    where finally we used the data-processing inequality. 
    Assumption~\ref{assmptn:joint-init-conv} concludes the proof.
\end{proof}

\begin{proof}[Proof of Theorem~\ref{thm:tvd-bound-infty}]
\textbf{Claim (i).}
    Using the elementary identity $\lceil x \rceil_+ = \mathbbm{1}_{\{x > 0\}} + \lceil x-1 \rceil_+$:
    \begin{equation*}
        \mathbb{E} \left[ \left\lceil ( \tau^{(L)} - t )_+/ L \right\rceil \right] = \mathbb{P} \left( \tau^{(L)} > t \right) +  \mathbb{E} \left[ \left\lceil ( \tau^{(L)} - L - t )_+ / L \right\rceil \right]
    \end{equation*}
    The first term satisfies $\lim_{L \to \infty}\mathbb{P}(\tau^{(L)} > t) = \mathbb{P}(\tau^{(\infty)} > t)$ by Theorem~\ref{thm:meeting-infty}.
    The remainder can be bounded as $ 0 \le \mathbb{E} \left[ \left\lceil ( \tau^{(L)} - L - t )_+ / L \right\rceil \right] \le \mathbb{E} \left[ \tau^{(L)}/ L \right],$ with the upper bound vanishing as $L \to \infty$ by assumption.
    This concludes the proof of the claim.

\textbf{Claim (ii).} 
    Using the square of the elementary identity:
    \begin{equation*}
        \mathbb{E} \left[ \left\lceil (\tau^{(L)} - t )_+ / L \right\rceil^2 \right] = \mathbb{P} \left( \tau^{(L)} > t \right) + 2\cdot \mathbb{E} \left[\left\lceil (\tau^{(L)} - L - t)_+ / L \right\rceil \right] + \mathbb{E} \left[ \left\lceil ( \tau^{(L)} - L - t )_+ / L \right\rceil^2 \right].
    \end{equation*}
    As before, $\lim_{L \to \infty}\mathbb{P}(\tau^{(L)} > t) = \mathbb{P}(\tau^{(\infty)} > t)$, and the remainder terms converge to zero by assumption.
    This concludes the proof.
\end{proof}

\begin{proof}[Proof of Theorem~\ref{thm:debias-infty}]
    It holds that $\Delta F_{L,t} = f(X_t^{(L)}) - f(Y_t^{(L)}) + \Delta F_{L, t+L}.$
    The boundedness of $f$, the data-processing inequality, and Assumption~\ref{assmptn:joint-init-conv} imply that $f(X_t^{(L)}) - f(Y_t^{(L)}) \implies f(X_t^{(\infty)}) - f(Y_t^{(\infty)})$ as $L \to \infty.$
    Since $\{\Delta F_{L, t+L} \ne 0\} \subseteq \{\tau^{(L)} \ge t+L\}$ and the probability of the latter event vanishes as $L\to\infty$ by Theorem~\ref{thm:meeting-infty}, we obtain that $\Delta F_{L, t+L} \overset{\mathrm{p}}{\to} 0$ as $L \to \infty.$ 
    Slutsky's theorem concludes the proof.
\end{proof}

\section{Geometric tail corrections} \label{app:geom-correction}

\paragraph{Notation.} 
Let $i^*_t := 0 \lor \left\lceil (\mathfrak{T}-t)/L \right\rceil$ and $t^* := t + i^*_t \cdot L.$

\subsection{Derivation of Lipschitz bounds} \label{app:geom-correction-lip}

Proposition~\ref{prop:f(tau)-geom-corr} derives the expressions of Section~\ref{sec:trunc-correction}.

\begin{proposition} \label{prop:f(tau)-geom-corr}
Assume that $\mathbb{P}(\tau > t) = C \rho^t$ for $t \ge \mathfrak{T}$.
Then, for all $t\ge0$:
\begin{align*}
\mathbb{E}\left[\left\lceil (\tau-t)_+ / L \right\rceil \right] 
    &=
    \mathbb{E} \left[ i^*_t \land \left\lceil (\tau-t)_+ / L \right\rceil \right]
    + C \cdot \frac{\rho^{t^*}}{1-\rho^L},\\
\mathbb{E}\left[\left\lceil (\tau-t)_+ / L \right\rceil^2 \right] 
    &=
    \mathbb{E} \left[ i^{*2}_t \land \left\lceil (\tau-t)_+ / L \right\rceil^2 \right]
    + C \cdot \frac{\rho^{t^*}}{1-\rho^L} \cdot \left( 2 i^*_t + \frac{1+\rho^L}{1-\rho^L} \right).
\end{align*}
\end{proposition}
\begin{proof}
Decomposing:
\begin{align*}
    \left\lceil (\tau-t)_+ / L \right\rceil 
    &= \sum_{i = 0}^{i^*_t -1} \mathbbm{1}\{\tau > t+iL\} + \sum_{i \ge i^*_t} \mathbbm{1}\{\tau > t+iL\} \\
    &= \sum_{i = 0}^{i^*_t -1} \mathbbm{1}\{ i < \left\lceil (\tau-t)_+ / L \right\rceil\} + \sum_{i \ge 0} \mathbbm{1}\{\tau > t^*+iL\} \\
    &= i^*_t \land \left\lceil (\tau-t)_+ / L \right\rceil + \left\lceil (\tau-t^*)_+ / L \right\rceil,
\end{align*}
and the tail model only applies to the second term.
Lemma~\ref{lemma:geomcorr-memoryless} then provides the first moment:
\begin{equation*}
    \mathbb{E}[\left\lceil (\tau-t)_+ / L \right\rceil ] =  \mathbb{E}[i^*_t \land \left\lceil (\tau-t)_+ / L \right\rceil] + C \cdot \frac{\rho^{t^*}}{1-\rho^L}.
\end{equation*}
For the second moment, we square the decomposition:
\begin{align*}
    \left\lceil (\tau-t)_+ / L \right\rceil^2 
    &= \left( i^*_t \land  \left\lceil (\tau-t)_+ / L \right\rceil +  \left\lceil (\tau-t^*)_+ / L \right\rceil \right)^2 \\
    &= i^{*2}_t\land  \left\lceil (\tau-t)_+ / L \right\rceil^2 + 2 i^*_t \cdot \left\lceil (\tau-t^*)_+ / L \right\rceil + \left\lceil (\tau-t^*)_+ / L \right\rceil^2,
\end{align*}
where the simplification of the cross-term can be checked, case-wise, for $\tau < t^*$ and the converse.
Lemma~\ref{lemma:geomcorr-memoryless} provides the expectations of the second and third terms, which completes the proof.
\end{proof}

Lemma~\ref{lemma:geomcorr-memoryless} is used in the proof of Proposition~\ref{prop:f(tau)-geom-corr}.
For this result, let $\geo_{+1}$ denote the right-shifted geometric distribution with support $\{1,2,\dots\}$.

\begin{lemma} \label{lemma:geomcorr-memoryless}
    Let $s\ge \mathfrak T$. Under the conditions of Proposition~\ref{prop:f(tau)-geom-corr},
    \begin{gather*}
        \left\lceil {(\tau-s)_+}/{L}\right\rceil \mid \{\tau > s \} \sim \geo_{+1}(1-\rho^L),\\
         \mathbb{E}\big[ \left\lceil {(\tau-s)_+}/{L}\right\rceil \big] = C \cdot \frac{\rho^{s}}{1-\rho^L}, \quad
        \mathbb{E}\big[ \left\lceil {(\tau-s)_+}/{L}\right\rceil^2 \big] = C \cdot \frac{(1+\rho^L)\cdot \rho^{s}}{(1-\rho^L)^2}.
    \end{gather*}
\end{lemma}
\begin{proof}
    Since $\mathbb{P}(\tau > t) = C \rho^{t}$ for $t\ge s$, it holds that $(\tau-s) \mid \{\tau > s \} \sim \geo_{+1}(1-\rho)$ and therefore $\left\lceil (\tau-s)_+ / L \right\rceil \mid \{\tau > s \} \sim \geo_{+1}(1-\rho^L).$
    Compute now that
    \begin{equation*}
        \mathbb{E}[\left\lceil {(\tau-s)_+}/ {L} \right\rceil \mid \tau > s ] = \frac{1}{1-\rho^L}, \quad 
        \mathbb{E}[\left\lceil {(\tau-s)_+}/{L} \right\rceil^2 \mid \tau > s ] = \frac{1+\rho^L}{(1-\rho^L)^2}.
    \end{equation*}
    Conclude the proof by using that $\mathbb{P}(\tau > s) = C \rho^{s}$ and applying the law of total expectation.   
\end{proof}

\subsection{Derivation of variance estimates} \label{app:geom-correction-var-f}

For simplicity, we perform calculations only for the single-rate model $\mathbb{E}[\Delta_t \Delta_{t+u}] = \rho_1^u \mathbb{E}[\Delta_t^2]$.
The extension to a mixture of geometrics in $u$ is straightforward by linearity of expectation, and is omitted.

Proposition~\ref{prop:singleterm-var-correction} provides the estimates of the term $\mathbb{E}[\Delta F_{L,t^*}^2]$ used in the estimate of $\var(F_{L,t})$.

\begin{proposition} \label{prop:singleterm-var-correction}
    Suppose that $\mathbb{E}[\Delta_s \Delta_t] = \rho_1^{s-t} \mathbb{E}[\Delta_t^2]$ and $\mathbb{E}[\Delta_{t}^2] = C_2 \cdot \rho_2^{2t}$ for all $s \ge t \ge \mathfrak{T}$.
    Then, for all $t\ge \mathfrak{T},$
    \begin{equation*}
        \mathbb{E}[\Delta F_{L,t}^2] 
        = C_2 \cdot \frac{(1+\rho_1^L) \cdot \rho_2^{2t}}{(1-\rho_1^L) \cdot (1-\rho_2^{2L})}.
    \end{equation*}
\end{proposition}
\begin{proof}
Expanding $\mathbb{E}[\Delta F_{L,t}^2] = \sum_{i\ge0} \mathbb{E}[\Delta_{t+iL}^2] + 2\sum_{j>i \ge 0} \mathbb{E}[\Delta_{t+iL} \Delta_{t+jL}] $ and using the geometric decay assumptions:
\begin{align*}
        \mathbb{E}[\Delta F_{L,t}^2] 
        &= \sum_{i\ge0} \Big(1 + 2 \sum_{j>i} \rho_1^{(j-i)L} \Big) \cdot \mathbb{E}[\Delta_{t+iL}^2] = \frac{1+\rho_1^L}{1-\rho_1^L}\sum_{i\ge 0} \mathbb{E}[\Delta_{t+iL}^2] = \frac{1+\rho_1^L}{1-\rho_1^L} \cdot \frac{C_2 \rho_2^{2t}}{1-\rho_2^{2L}}.
\end{align*}
\end{proof}

To derive a sharp estimate for the term $\mathbb{E}\big[\big(\sum_{t=B}^{B+T-1}\Delta F_{L,t^*}\big)^2\big]$ used in the correction of the time-averaged estimator, we need to compute interaction terms $\mathbb{E}[\Delta F_{L,t} \Delta F_{L,s}]$ for $s,t \ge \mathfrak{T}$. 
Proposition~\ref{prop:deltaFt-innerprod} provides their closed form expressions.

\begin{proposition} \label{prop:deltaFt-innerprod}
    Let $s \ge t \ge \mathfrak{T}$ and define the quotient $q = \lfloor (s-t)/ L\rfloor$ and remainder $r = (s-t) \bmod L.$
    Under the conditions of Proposition~\ref{prop:singleterm-var-correction},
    \begin{equation*}
       \mathbb{E}[\Delta F_{L,t} \Delta F_{L,s}] = \frac{C_2 \cdot \rho_2^{2t}}{1-\rho_1^L} \cdot \left[ \rho_1^{r} \cdot \frac{\rho_1^{qL} - \rho_2^{2qL}}{1 - (\rho_2^{2L}/\rho_1^L)} + \rho_2^{2qL} \cdot \frac{\rho_1^r + (\rho_2^2/\rho_1)^r \cdot \rho_1^{L}}{1-\rho_2^{2L}} 
    \right].
    \end{equation*}
    When $\rho_2^2/\rho_1=1,$ the same result holds with the substitution $\lim_{\rho_2^2/\rho_1 \to 1}\frac{\rho_1^{qL} - \rho_2^{2qL}}{1 - (\rho_2^{2L}/\rho_1^L)} = q \cdot \rho_1^{qL}$.
\end{proposition}
\begin{proof}
   We assume that $\rho_2^2/\rho_1 \ne 1;$ the alternative is handled by l'Hospital's rule.
   We repeatedly use the identity $\mathbb{E}[\Delta_t \Delta F_{L,s}] = C_2 \cdot \rho_2^{2t} \cdot  \frac{\rho_1^{s-t}}{1-\rho_1^L}$, valid for $s\ge t \ge \mathfrak{T}$ and derived from the geometric decay assumptions.

\textbf{Case $q=0.$} Since $\Delta F_{L,t} = \Delta_t + \Delta F_{L,t+L}$ and similarly for $\Delta F_{L,t+r}$:
\begin{align*}
    \mathbb{E}[\Delta F_{L,t} \Delta F_{L,t+r}]
    &= \mathbb{E}[\Delta_t \Delta F_{L,t+r}] + \mathbb{E}[\Delta_{t+r} \Delta F_{L,t+L}] + \mathbb{E}[\Delta F_{L,t+L} \Delta F_{L,t+L+r}] \\
    &= C_2 \cdot \rho_2^{2t} \cdot  \frac{\rho_1^{r}}{1-\rho_1^L} + C_2 \cdot \rho_2^{2(t+r)} \cdot \frac{\rho_1^{L-r}}{1-\rho_1^L} + \mathbb{E}[\Delta F_{L,t+L} \Delta F_{L,t+L+r}]\\
    &=  C_2 \cdot \rho_2^{2t} \cdot \frac{\rho_1^r + (\rho_2^2/\rho_1)^r \cdot \rho_1^{L}}{1-\rho_1^L} + \mathbb{E}[\Delta F_{L,t+L} \Delta F_{L,t+L+r}].
\end{align*}
Recognize that $\mathbb{E}[\Delta F_{L,t+L} \Delta F_{L,t+L+r}]$ is also covered by this calculation with the substitution $t \leftarrow (t{+}L)$. 
The claimed expression follows by induction:
\begin{equation*}
    \mathbb{E}[\Delta F_{L,t} \Delta F_{L,t+r}] = C_2 \cdot \rho_2^{2t} \cdot \frac{\rho_1^r + (\rho_2^2/\rho_1)^r \cdot \rho_1^{L}}{(1-\rho_2^{2L}) \cdot (1-\rho_1^L)}.
\end{equation*}

\textbf{Case $q>0.$}
Decomposing and handling the second term using case $q=0$:
\begin{align*}
    \mathbb{E}[\Delta F_{L,t} \Delta F_{L,t+qL+r}]
    &= \sum_{i=0}^{q-1} \mathbb{E}\left[\Delta_{t+iL} \Delta F_{L,t+qL+r}\right] + \mathbb{E}[\Delta F_{L,t+qL} \Delta F_{L,t+qL+r}] \\
    &= \sum_{i=0}^{q-1} C_2 \cdot \rho_2^{2(t+iL)} \cdot \frac{ \rho_1^{ (q-i)L+r}}{1-\rho_1^L} + C_2 \cdot \rho_2^{2(t+qL)} \cdot \frac{\rho_1^r + (\rho_2^2/\rho_1)^r \cdot \rho_1^{L}}{(1-\rho_2^{2L}) \cdot (1-\rho_1^L)}\\
    &= \frac{C_2 \cdot \rho_2^{2t}}{1-\rho_1^L} \cdot \left[ \rho_1^{qL+r} \cdot \frac{1 - (\rho_2^{2L}/\rho_1^L)^{q}}{1 - (\rho_2^{2L}/\rho_1^L)} 
    + \rho_2^{2qL} \cdot \frac{\rho_1^r + (\rho_2^2/\rho_1)^r \cdot \rho_1^{L}}{1-\rho_2^{2L}} 
    \right],
\end{align*}
as claimed.
\end{proof}

\subsection{Fast computation of variance estimates} \label{app:geom-correction-fast}

\begin{algorithm}[htb]
\caption{Computation of $\mathbb{E}\big[\big(\sum_{t=B}^{M}\Delta F_{L,t^*}\big)^2\big]$ for $B=0,\dots,M$} \label{alg:var_seq}
\KwIn{Lag $L$, upper range $M$, tail parameters $C_2, \rho_1, \rho_2$ and $\mathfrak{T}$.}
\For{$t  \leftarrow M$ \KwTo $0$}{
    $t^* \leftarrow t+ \lceil (\mathfrak{T}-t)_+ / L \rceil \cdot L$\;
    $A_t \leftarrow C_2 \cdot \frac{(1+\rho_1^L) \cdot \rho_2^{2t^*}}{(1-\rho_1^L) \cdot (1-\rho_2^{2L})}$\;
    \eIf{$t \ge \mathfrak{T}$}{
        Compute $B_t$ using equation~\eqref{eqn:Bt_above}.\;
    }{
        Compute $B_t$ using equations~\eqref{eqn:Bt_below_1},~\eqref{eqn:Bt_below_2}, and~\eqref{eqn:Bt_above}.\;
    }
}
\Return $\mathtt{suffix\_sum}\left((2B_t - A_t)_{t=0}^M\right)$
\end{algorithm}

Algorithm~\ref{alg:var_seq} computes $\mathbb{E}\big[\big(\sum_{t=B}^{M}\Delta F_{L,t^*}\big)^2\big]$ for $B\in \{0,\dots, M\} $ in $O(M)$ by exploiting the geometric series structure induced by Proposition~\ref{prop:deltaFt-innerprod}.
This allows us to obtain truncation-error corrected estimates of $(\var( F_{L,B,M-B+1} ))_{B=0}^M$ at linear cost in our experiments.

\paragraph{Derivation of Algorithm~\ref{alg:var_seq}.}

Let $A_t := \mathbb{E}[\Delta F_{L,t^*}^2],$ evaluated via Proposition~\ref{prop:singleterm-var-correction}, and let $B_t := \sum_{s=t}^{M} \mathbb{E}[\Delta F_{L,t^*} \Delta F_{L,s^*}]$.
We can now express the unnormalized quantity of interest as a suffix sum:
\begin{align*}
    \mathbb{E}\left[\left(\sum_{t=B}^{M} \Delta F_{L,t^*}\right)^2\right] = \sum_{t=B}^M \left( 2 \sum_{s=t}^{M} \mathbb{E}[\Delta F_{L,t^*} \Delta F_{L,s^*}] - \mathbb{E}[\Delta F_{L,t^*}^2] \right) =: \sum_{t=B}^M \left( 2 B_t - A_t \right).
\end{align*}
The derivation of Algorithm~\ref{alg:var_seq} is concluded by the closed-form expression of $B_t,$ below.

\subparagraph{Case $t \ge \mathfrak{T}$.}

Since $(t^*,s^*) = (t,s),$ summing terms with Proposition~\ref{prop:deltaFt-innerprod} gives:
\begin{equation} \label{eqn:Bt_above}
\begin{aligned}
    B_t = \frac{C_2 \rho_2^{2t}}{1-\rho_1^L} \Bigg(
        & \frac{\rho_1^L}{\rho_1^L - \rho_2^{2L}} \sum_{d=0}^{M-t} \left( \rho_1^{d} - \rho_2^{2L \lfloor d/L \rfloor} \rho_1^{d \bmod L} \right) \\
        & + \frac{1}{1-\rho_2^{2L}} \sum_{d=0}^{M-t} \rho_2^{2L \lfloor d/L \rfloor} \left( \rho_1^{d \bmod L} + \rho_1^L \left( \rho_2^2/\rho_1 \right)^{d \bmod L} \right)
        \Bigg).
\end{aligned}
\end{equation}
Since $\sum_{d=0}^D x^d$ and $\sum_{d=0}^D x^{\lfloor d/L \rfloor} y^{d \bmod L}$ can be evaluated in $O(1)$, so can $B_t$. 
When $\rho_1^L = \rho_2^{2L}$, we substitute the l'Hospital limit of the first term.

\subparagraph{Case $t < \mathfrak{T}$.}

Splitting the sum at $s=t^*$ and defining $u := (t^*-1) \land M$,
\begin{equation} \label{eqn:Bt_below_1}
    B_t = \sum_{s = t}^{u} \mathbb{E}[\Delta F_{L,t^*}\Delta F_{L,s^*}]
    + \mathbbm{1}_{\{t^* \le M\}} \cdot B_{t^*}  =: B_{t:u} + \mathbbm{1}_{\{t^* \le M\}} \cdot B_{t^*}.
\end{equation}
Since for $s\in[t, u]$ it holds that $|s^* - t^*| < L$, Proposition~\ref{prop:deltaFt-innerprod} gives
\begin{equation}\label{eqn:Bt_below_2}
    B_{t:u} = \frac{C_2}{(1-\rho_1^L)(1-\rho_2^{2L})} \sum_{s=t}^{u} \rho_2^{2 (t^* \land s^*)} \left( \rho_1^{|s^*-t^*|} + \rho_2^{2|s^*-t^*|} \rho_1^{L-|s^*-t^*|} \right).
\end{equation}
This can be evaluated in $O(1)$ by counting the cycles of the modulo remainders; we avoid further details.
Finally, we evaluate $B_{t^*}$ using equation~\eqref{eqn:Bt_above}.

\paragraph{Bypassing the recursion.}

When $B \ge \mathfrak{T}$, there additionally exists an $O(1)$ expression for $\mathbb{E}\big[\big(\sum_{t=B}^{M}\Delta F_{L,t^*}\big)^2\big]$ that bypasses the recursion of Algorithm~\ref{alg:var_seq} entirely.
We avoid details here and refer to the implementation at \url{https://github.com/tamaspapp/llagcouplings}. 

\subsection{Diagnostic plots} \label{app:diagnostics}

\begin{figure}[tb]
    \centering
    \includegraphics[width=\textwidth]{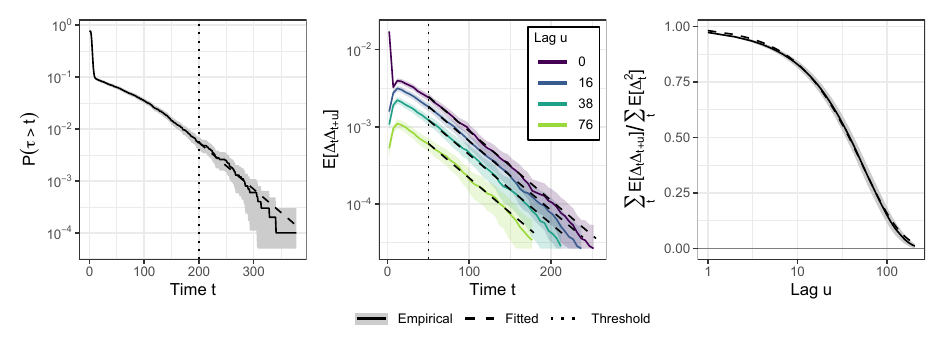}
    \caption{Diagnostics for truncation-corrected estimates of Section~\ref{sec:trunc-correction}.
    Shaded areas represent pointwise 95\% confidence intervals.
    The plots correspond to the DPMM example of Section~\ref{sec:experiments} with $L=1$, the single-cluster initialization, and $10{,}000$ replicates.
    The second and third panels use the same threshold $\mathfrak{T} = 50$.}
    \label{fig:diagnostics}
\end{figure}

Figure~\ref{fig:diagnostics} exemplifies diagnostics plots for the parametric models underpinning the estimates of Section~\ref{sec:trunc-correction}.
The first panel compares the empirical survivor function with the fitted tail model.
The model fits well when it closely follows the data and when the empirical decay appears geometric.
The second panel plots empirical and fitted curves $\mathbb{E}[\Delta_t \Delta_{t+u}]$ against $t$, for several values of $u.$
The modeling assumptions, $\mathbb{E}[\Delta_t \Delta_{t+u}]$ being geometric in $t$ and separable in $(t,u)$, are sensible when the empirical curves are parallel lines on the logarithmic scale.
The fitted model is sensible when the fitted curves closely follow the data.
Since the $u$-dependence is fitted based on $\sum_{t\ge\mathfrak{T}}\mathbb{E}[\Delta_t \Delta_{t+u}] / \sum_{t\ge\mathfrak{T}}\mathbb{E}[\Delta_t^2]$, the third panel compares empirical and fitted estimates of this quantity.
Here we seek overlap between the empirical and fitted curves.
In this setting, the diagnostics indicate that the models fit the data well.

Figure~\ref{fig:diagnostics} also illustrates that different thresholds $\mathfrak{T}$ may be appropriate for different estimates.
In particular, the threshold $\mathfrak{T} = 50$ found appropriate for $\mathbb{E}[\Delta_t \Delta_{t+u}]$ would have provided an overly conservative model for the tail of the survivor function $\mathbb{P}(\tau > t)$, since the decay rate of the latter continues to decrease toward its steady state past that time.

\section{Calculations for AR(1) process} \label{app:ar1}

We describe how to evaluate ground truth statistics when $\bar P$ is the reflection-maximal coupling of univariate AR(1) processes.
Let $P(x, \cdot) = \mathcal{N}(\rho x, 1-\rho^2)$ be the marginal transition kernel.
For notational convenience, we shift the indexing for the $X$-chain by $-L$, so the lagged coupling proceeds as $X_{-L}\sim \pi_0$, $X_t \sim P(X_{t-1},\cdot)$ for $t \in (-L, 0]$, then $Y_{0}\sim \pi_0$, and finally $(X_t,Y_t)\sim \bar P ((X_{t-1},Y_{t-1}), \cdot)$ for $t\ge 1.$
Note that we allow for arbitrary couplings of $(X_0, Y_0).$

Following \citet[Section~4.4]{papp2025methodology}, the quantities $\mathbb{P}(\tau > t),$ $\mathbb{E}[(X_t - Y_t)^2],$  $\mathbb{E}[X_t Y_s],$ $\mathbb{E}[X_t X_s]$ can be evaluated to numerical precision using analytical expressions and/or one-dimensional quadrature. 
We henceforth assume that each of these quantities can be evaluated in $O(1)$.

\subsection{Lipschitz bounds}

We evaluate moments of the discrete-metric Lipschitz bounds as in \citet[Section~4.4]{papp2025methodology}, summing terms of the truncated sequence $(\mathbb{P}(\tau > t))_{t=0}^{\mathfrak{T}-1}$ explicitly and imputing the remaining geometric tail via:
\begin{align*}
    \mathbb{E}[\lceil (\tau-t)_+ /L  \rceil] &\approx  \sum_{i = 0}^{i^*-1} \mathbb{P}(\tau > t+iL) + C \cdot \frac{\rho^{t+i^* L}}{1-\rho^L}, \\
    \mathbb{E}[\lceil (\tau-t)_+ /L \rceil^2] &\approx \sum_{i = 0}^{i^* -1} (2i+1) \cdot \mathbb{P}(\tau > t+iL) + C \cdot  \frac{\rho^{t+i^* L}}{1-\rho^L} \cdot  \left(2 i^* + \frac{1+\rho^L}{1-\rho^L}\right), 
\end{align*}
where $i^* := \lceil (\mathfrak{T} {-} t)_+ / L \rceil$ is the first imputed index, and $C := \mathbb{P}(\tau > \mathfrak{T}{-}1) / \rho^{\mathfrak{T}-1}$.
This closely resembles the method of Section~\ref{sec:trunc-correction}.

\subsection{Variance of unbiased estimators}

We describe how to evaluate the variances of unbiased estimators for the test function $f(x)=x.$

\paragraph{Notation.}
We drop the lag subscripts $L$. 
Recall that the single-term unbiased estimator is $F_t = X_{t-L} + \Delta F_t$ with $\Delta F_t = \sum_{i \ge 0} \Delta_{t+iL}$ and $\Delta_t = X_t - Y_t$.
Here it is convenient to use the notation $F_{k:m} = \frac{1}{m-k+1} \sum_{t=k}^m F_t$ for the time-averaged estimator \citep{jacob2020unbiased}.
We define $\Delta_{\oplus t}^2:= \sum_{i \ge 0} \Delta_{t+iL}^2,$ $F_{\oplus k:m}: = \sum_{t=k}^m F_t, $ $X_{\oplus k:m}: = \sum_{t=k}^m X_t,$ $\Delta F_{\oplus k:m}: = \sum_{t=k}^m \Delta F_t.$
We use the convention $\sum_{i=t}^s (\cdot)= 0$ for $t>s$, whence $F_{\oplus t:s} = X_{\oplus t:s}=0$ for $t>s$.

\subsubsection{Single-term estimator}

The variance of the single-term estimator can be expressed as \citep[Theorem~4.4.2]{papp2025methodology}:
\begin{equation} \label{eqn:ar1_singleterm_var}
    \var(F_t) = \mathbb{E}[F_t^2] = \mathbb{E}[X_{t-L}^2] + \frac{2}{1-\rho^L} \cdot \mathbb{E}[X_{t-L}\Delta_t] + \frac{1+\rho^L}{1-\rho^L} \cdot \mathbb{E}[\Delta_{\oplus t}^2].
\end{equation}
We evaluate $\mathbb{E}[\Delta_{\oplus t}^2]$ analogously to the Lipschitz bounds, summing terms of $(\mathbb{E}[\Delta_t^2])_{t=0}^{\mathfrak{T}-1}$ and imputing the remaining geometric tail $\mathbb{E}[\Delta_t^2] \sim \rho^t$. 
(The geometric tail is established in \citet[Appendix~B.2.4]{papp2025methodology}.)
The other terms are available in $O(1)$.

We evaluate $(\var(F_t))_{t=0}^m$ in $O(m + \mathfrak{T})$ using an $L$-strided suffix sum applied to $(\mathbb{E}[\Delta_{\oplus t}^2])_{t=0}^m$.

\subsubsection{Time-averaged estimator, varying the burn-in}

\paragraph{Fixed number of iterations.}

We evaluate the sequence $(\var(F_{k:m}))_{k=0}^m$ of variances of time-averaged estimators as a rescaled $O(m)$ suffix sum of an $O(m)$ suffix sum, using the identity:
\begin{equation*}
 \var(F_{k:m}) = \frac{1}{(m-k+1)^2} \sum_{t=k}^m \left( \mathbb{E}[F_t^2] + 2 \mathbb{E}[F_t F_{\oplus (t+1):m}] \right).
\end{equation*}

It remains to evaluate the summand. 
We evaluate the first term $\mathbb{E}[F_t^2]$ using~\eqref{eqn:ar1_singleterm_var}.
To evaluate the second term, we expand:
\begin{equation*}
    \mathbb{E}[F_{t} F_{\oplus (t+1):m}] = 
    \underbrace{\mathbb{E}[X_{t-L} F_{\oplus (t+1):m} ]}_{=: \mathcal{A}_t}
    + \underbrace{\mathbb{E}[X_{\oplus (t+1 - L):(m - L)} \Delta F_{t}]}_{:=\mathcal{C}_t}
    + \underbrace{\mathbb{E}[\Delta F_{t} \Delta F_{\oplus (t+1):m}]}_{:=\mathcal{D}_t}.
\end{equation*}
We evaluate $\mathcal{A}_t$ using the Markov property of the joint process:
\begin{equation*}
    \mathcal{A}_t = \mathbb{E}[X_{t-L} F_{\oplus (t+1):m} ] = \frac{\rho(1-\rho^{m-t})}{1-\rho} \cdot \left( \mathbb{E}[X_{t-L}^2] + \frac{1}{1-\rho^L} \cdot \mathbb{E}[X_{t-L} \Delta_{t}] \right).
\end{equation*}
Finally, Lemma~\ref{lemma:timeavg-CD-recursion} provides recursions for $\mathcal{C}_t, \mathcal{D}_t$.

\begin{lemma} \label{lemma:timeavg-CD-recursion}
Let $\mathcal{R}_t := \sum_{s=t+1}^{m \land (t+L)} \mathbb{E}[X_{s-L} \Delta_t]$ and
$\mathcal{S}_t := \sum_{s=t+1}^{m \land (t+L)} \rho^{t+L-s} \cdot \mathbb{E}[\Delta_{\oplus s}^2],$ which,
initialized from $\mathcal{R}_m = \mathcal{S}_m = 0$, satisfy the recursions
\begin{align*}
\mathcal{R}_{t-1} &= \mathbb{E}[X_{t-L} \Delta_{t-1}]
    + \frac{1}{\rho} \left( \mathcal{R}_{t}
    - \mathbbm{1}_{\{t \le m-L\}} \cdot  \mathbb{E}[X_{t} \Delta_{t}]  \right), \\
\mathcal{S}_{t-1} &= \rho^{L-1} \cdot \mathbb{E}[\Delta_{\oplus t}^2]
    + \frac{1}{\rho} \left( \mathcal{S}_{t}
    - \mathbbm{1}_{\{t \le m-L\}} \cdot  \mathbb{E}[\Delta_{\oplus (t+L)}^2] \right).
\end{align*}
Then, $\mathcal{C}_t$, $\mathcal{D}_t$ satisfy the recursions
\begin{align*}
\mathcal{C}_{t} &= \frac{\mathcal{R}_t}{1-\rho^L}
    + \mathbbm{1}_{\{t < m-L\}} \cdot  \left( \frac{\rho(1-\rho^{m-L-t})}{1-\rho} \cdot  \mathbb{E}[X_{t} \Delta_{t}]
    + \mathcal{C}_{t+L} \right), \\
\mathcal{D}_{t} &= \frac{\mathcal S_{t}}{1-\rho^L} 
    + \frac{\rho(1 - \rho^{L\land (m-t)})}{(1-\rho)(1-\rho^L)} \cdot \mathbb{E}[\Delta_{\oplus t}^2] 
    + \mathbbm{1}_{\{ t < m -L \}} \cdot  \left( \frac{\rho^{L+1}(1 - \rho^{m-L-t})}{(1-\rho)(1-\rho^L)} \cdot \mathbb{E}[\Delta_{t}^2] 
    + \mathcal{D}_{t+L} \right).
\end{align*}
\end{lemma}

Tracing through the calculation, we see that $O(m)$ steps suffice once $(\mathbb{E}[\Delta_{\oplus t}^2])_{t=0}^m$ has been computed, so that the overall complexity of computing $(\var(F_{k:m}))_{k=0}^m$ is $O(m + \mathfrak{T}).$

\paragraph{Fixed integration time.}

A similar recursion allows for the efficient computation of the sequence $(\var(F_{L,B,T}))_{B=0}^{\bar B} = (\var(F_{B:(B+T-1)}))_{B=0}^{\bar B}$:
\begin{align*}
    \mathbb{E}[F_{\oplus B:(B+T-1)}^2] 
    = \mathbb{E}[F_{\oplus (B+1):(B+T)}^2] 
    &-  \mathbb{E}[F_{B+T}^2] - 2 \mathbb{E}[F_{B+T} F_{\oplus (B+1):(B+T-1)} ] \\
    &+ \mathbb{E}[F_{B}^2] + 2 \mathbb{E}[F_{B} F_{\oplus (B+1):(B+T-1)} ].
\end{align*}
Then $\var(F_{B:(B+T-1)}) = T^{-2}\,\mathbb{E}[F_{\oplus B:(B+T-1)}^2]$.
The initialization $\mathbb{E}[F_{\oplus \bar B:(\bar B+T-1)}^2]$ and the evaluation of the terms of the recursion are similar to the case of fixed number of iterations; we avoid further details.

\subsubsection{Proof of Lemma~\ref{lemma:timeavg-CD-recursion}.}

\begin{proof}

\textbf{$\mathcal{C}$-recursion.}
Since $\Delta F_{t} = \Delta_t + \Delta F_{t+L},$ $\mathcal{C}_{t}= \sum_{s=t+1-L}^{m-L} \mathbb{E}[X_{s} \Delta F_t]$ equals 
\begin{align*}
    \mathcal{C}_{t} 
    &= \sum_{s=t+1-L}^{t\land (m-L)} \mathbb{E}[X_{s} \Delta F_{t}] + \sum_{s=t+1}^{m-L} \mathbb{E}[X_{s} \Delta_{t}] + \mathcal{C}_{t+L} \\
    &= \frac{1}{1-\rho^L} \sum_{s=t+1-L}^{t\land (m-L)} \mathbb{E}[X_{s} \Delta_{t}]
    + \frac{\rho(1-\rho^{ 0 \lor (m-L-t)})}{1-\rho} \cdot \mathbb{E}[X_{t} \Delta_{t}] + \mathcal{C}_{t+L},
\end{align*}
where we finally used the Markov property.
This equates to the claimed recursion, since $\mathcal{C}_{s}=0$ for $s\ge m.$
The recursion for $\mathcal R_{t} := \sum_{s=t+1}^{m \land (t+L)} \mathbb{E}[X_{s-L} \Delta_t]$ follows similarly.

\textbf{$\mathcal{D}$-recursion.} 
Proceeding analogously to the $\mathcal{C}$-calculation,
$\mathcal{D}_{t}= \sum_{s=t+1}^{m} \mathbb{E}[\Delta F_s \Delta F_t]$ equals
\begin{align*}
\mathcal{D}_{t} 
    &= \sum_{s=t+1}^{(t+L)\land m} \mathbb{E}[\Delta F_s \Delta F_t] + \sum_{s=t+L+1}^{m} \mathbb{E}[\Delta F_s \Delta_t] + \mathcal{D}_{t+L} \\
    &= \sum_{s=t+1}^{(t+L)\land m} \mathbb{E}[\Delta F_s \Delta F_t] + \sum_{s=t+L+1}^{m} \frac{\rho^{s-t}}{1-\rho^L} \cdot \mathbb{E}[\Delta_t^2] + \mathcal{D}_{t+L} \\
    &= \sum_{s=t+1}^{(t+L)\land m} \mathbb{E}[\Delta F_s \Delta F_t] + \frac{\rho^{L+1} - \rho^{(L+1) \lor(m-t+1)}}{(1-\rho)(1-\rho^L)} \cdot \mathbb{E}[\Delta_{t}^2] + \mathcal{D}_{t+L}.
\end{align*}
We evaluate the first term using the identity $\mathbb{E}[\Delta F_s \Delta F_t] = \frac{\rho^{s-t}}{1-\rho^L}\cdot \mathbb{E}[\Delta_{\oplus t}^2] +  \frac{\rho^{t+L-s}}{1-\rho^L} \mathbb{E}[\Delta_{\oplus s}^2]$, which holds for $s \in [t,t+L]$ by calculations analogous to case $q=0$ of Proposition~\ref{prop:deltaFt-innerprod}. 
Whence,
\begin{equation*}
    \sum_{s=t+1}^{(t+L)\land m} \mathbb{E}[\Delta F_s \Delta F_t] = \frac{\rho(1 - \rho^{L\land (m-t)})}{(1-\rho)(1-\rho^L)} \cdot \mathbb{E}[\Delta_{\oplus t}^2] + \frac{\mathcal S_{t}}{1-\rho^L},
\end{equation*}
where $\mathcal{S}_t := \sum_{s=t+1}^{m \land (t+L)} \rho^{t+L-s} \cdot \mathbb{E}[\Delta_{\oplus s}^2].$
It is thus clear that the claimed recursion for $\mathcal{D}_t$ holds.
The recursion for $\mathcal{S}_t$ follows by symmetry to that of $\mathcal{R}_t$. 
This concludes the proof.

\end{proof}

\section{Numerical experiments} \label{app:experiments}

\subsection{Models}

\paragraph{Probit regression.}

We considered the probit regression model
\begin{align*}
    \beta \sim \mathcal N(0_d, 10 \cdot \mathrm I_d), \quad
    y_i \mid \beta \sim \mathrm{Bernoulli}(\Phi(x_i^\top \beta)) \textup{ for } i \in [[n]].
\end{align*}
The design matrix $X \in \mathbb{R}^{n\times d}$ with rows $X_{i, \cdot} = x_i \in \mathbb{R}^{d}$ was obtained by centering and scaling the covariates and adding an intercept. 
We considered the Sonar dataset \citep{sejnowski1988sonar} ($n=208$, $d=61$).

\paragraph{Poisson regression.}

We considered the Poisson regression model with softplus link
\begin{align*}
    y_i \mid \beta \sim \mathrm{Poisson}\big(\log\{1 + \exp(x_i^\top \beta)\}\big) \textup{ for } i \in [[n]],
\end{align*}
with flat prior on $\beta \in \mathbb{R}^d$, following \cite{prado2026metropolis}.
We considered the insurance claims dataset of \cite{charpentier2014computational}, with $n=678{,}013$ policies and $d=9$ covariates after the addition of an intercept.
We centered and scaled the covariates.
The test function was the intercept.

\paragraph{Variable selection.}

We considered variable selection in the Gaussian linear regression model
\begin{align*}
    \gamma_j \sim \mathrm{Bernoulli}(h) \textup{ for } j \in [[p]], \quad
    \beta_j \mid \sigma^2, \gamma \sim \mathcal{N}(0, \sigma^2g ) \textup{ for } j \in \gamma, \quad
    y \mid \beta, \sigma^2, \gamma \sim \mathcal{N}(X_\gamma\beta_\gamma, \sigma^2 \mathrm{I}_n),
\end{align*}
with flat prior $p(\log (\sigma^2) ) \propto 1$ and $(g, h) = (100, 0.05)$.
The target was the marginal posterior distribution
\begin{equation*}
    \pi(\gamma) \propto \Big(\tfrac{h}{1-h}\Big)^{|\gamma|} \, g^{-|\gamma|/2} \, \det\!\big(X_\gamma^\top X_\gamma + g^{-1}\mathrm{I}\big)^{-1/2}
    \Big(\|y\|^2 - y^\top X_\gamma \big(X_\gamma^\top X_\gamma + g^{-1}\mathrm{I}\big)^{-1} X_\gamma^\top y\Big)^{-n/2}.
\end{equation*}
We considered the protein activity data of \cite{clyde1998protein} ($n=96$, $d=88$), where the dimension $d$ arose from dichotomizing categorical variables, including the two-way interactions of the main effects, and including the squares of the continuous factors.
We centered and scaled $(X,y)$.
This setup mirrors \citeapp{moran2019variance}.
The test function was the indicator of the interaction between buffer level \texttt{TRS} and detergent level \texttt{N}.

\paragraph{DPMM.}
We considered the posterior distribution $\Pi \mid W_{1:n}$ of the conjugate Dirichlet process mixture model (DPMM)
\begin{align*}
    \Pi \sim P_0,\quad
    \mu_A \sim \mathcal{N}(\mu_0, \Sigma_0) \textup{ for } A \in \Pi, \quad
    W_j \mid \mu_A \sim \mathcal{N}(\mu_A, \Sigma_1) \textup{ for } j \in A,
\end{align*}
where $P_0(\pi) \propto \alpha^{|\pi|} \prod_{A\in\pi}(|A|-1)!$ is a distribution over partitions $\pi$ of the integers $\{1,\dots, n\}$.

We followed the setup of the ``\textsc{Gene}" experiment of \citet[Section~5]{nguyen2022many}, clustering the same preprocessed subset of the single-cell RNA sequencing dataset of \cite{zeisel2015cell} ($n=200$, $d=50$), and fixing hyperparameters to $(\mu_0, \Sigma_0, \Sigma_1, \alpha)=(0_d, \diag_d(0.5^2), \diag_d(1.3^2), 1)$.
The test function was the proportion of points in the largest cluster, $f(\pi) = \sup_{A\in \pi} |A|/n$.
This was selected based on preliminary runs as the worst mixing test function among a pool of summaries: the proportion of points in the top-$k$ clusters for $k\in[[5]]$, and the co-clustering probabilities among pairs of the first 5 points.

\subsection{Algorithms}

\paragraph{Data augmentation Gibbs.}
We sampled from the probit model using the data augmentation Gibbs sampler of \cite{albert1993bayesian}.
Each iteration draws truncated normal auxiliary variables for $i\in[[n]]$,
\begin{equation*}
    z_i \mid \beta \sim
    \begin{cases}
      \mathcal{N}_+\big(x_i^\top \beta, 1\big) & \text{if } y_i = 1,\\[8pt]
      \mathcal{N}_-\big(x_i^\top \beta, 1\big) & \text{if } y_i = 0,
    \end{cases}
\end{equation*}
where $\mathcal{N}_+, \mathcal{N}_-$ denote normal distributions truncated to, respectively $(0, \infty)$ and $(-\infty, 0)$.
It then draws regression coefficients from
\begin{equation*}
    \beta \mid z \sim \mathcal{N}_d\left(\Omega \cdot X^\top z, \Omega \right),
    \qquad \Omega = (\Sigma_0^{-1} + X^\top X)^{-1},
\end{equation*}
where $\Sigma_0 = 10 \cdot \mathrm I_d$ is the prior variance.

We coupled the kernels using an optimal transport coupling of the auxiliary variable updates (sampling using the same uniform variate applied to the respective inverse-CDFs), and a reflection-maximal coupling \citep{jacob2020unbiased} of the regression coefficient updates.
The cost of the coupling was approximately $\cost(\bar P) = 2$ in our implementation.

\paragraph{MALA.}
The Metropolis-adjusted Langevin algorithm (MALA) proceeds by drawing a proposal from
\begin{equation*}
    q(y \mid x) = \mathcal{N}\left( y \Bigm| x + \frac{1}{2} \cdot \Sigma \cdot \nabla \log \pi(x) , \Sigma \right)
\end{equation*}
and accepting or rejecting it with the usual Metropolis--Hastings step: the proposal is accepted with probability $1\land \frac{\pi(y) \cdot q(x \mid y)}{\pi(x) \cdot q(y \mid x)} $, otherwise the sampler remains at the same state.
To improve robustness \citep{grazzi2026randomized} we used a mixture of MALA kernels, jittering $\Sigma = \lambda \cdot \bar\Sigma$ around a base value $\bar\Sigma$ with $\lambda \sim \text{Exponential}(1)$.
In the probit experiments, $\bar\Sigma$ was set proportional to the covariance of the Laplace approximation times the scaling factor $1.65^2 \cdot d^{-1/3}$, broadly following optimal tuning guidelines \citepapp{roberts1998optimal} and resulting in an acceptance rate of 46\% at stationarity.

For the coupling, we synchronized the jitter $\lambda$, used a reflection-maximal coupling of the proposals, and used a maximal coupling of the acceptance steps.
The cost of the coupling was approximately $\cost(\bar P) = 2$ in our implementation.

\paragraph{MCMC for tall data.}
We sampled from the Poisson regression model using the Metropolis--Hastings with scalable subsampling (MH--SS) algorithm of \cite{prado2026metropolis}, with second-order control variates.
The MH-SS kernel proposes $\beta' \sim \mathcal{N}(\beta, (1.5^2/d) \cdot \Sigma)$ from the current state $\beta,$ where $\Sigma$ is the negative inverse-Hessian at the mode.
A two-stage delayed acceptance mechanism \citepapp{christen2005markov} then accepts the proposal.
The first stage accepts the proposal with a probability $\alpha(\beta, \beta')$.
The second stage accepts with a random probability $1 \land \prod_{i \in [[n]]} \eta_i(\beta, \beta')^{S_i},$ where $S_i \sim \mathrm{Poisson}(\phi_i(\beta, \beta'))$ independently for $i \in [[n]]$.
Given bounds $\bar\phi_i(\beta,\beta') \ge \phi_i(\beta,\beta')$, variables $S_{1:n}$ are drawn by Poisson thinning \citepapp{lewis1979simulation}, sampling from a dominating variate $\mathrm{Poisson}(\sum_{i \in[[n]]} \bar\phi_i)$.
The overall acceptance rate of the method was $47\%$ at stationarity.

The method avoids $\Theta(n)$ per-iteration cost since evaluation of $\alpha(\beta, \beta')$ and $\sum_{i \in[[n]]} \bar \phi_i(\beta,\beta')$ is inexpensive, see \cite{prado2026metropolis} for details, and since only indices $\{i : S_i > 0\}$ need to be evaluated in the acceptance step.

For the coupling, we used a reflection-maximal coupling of the proposals and common uniforms for both acceptance stages. 
In the second stage, we thin the draws for chains (1) and (2) from a dominating variate $\mathrm{Poisson}(\sum_{i \in[[n]]} \bar\phi_i^{(1)} \lor \bar\phi_i^{(2)})$ using common uniforms.
The cost of the coupling was approximately $\cost(\bar P) = 2$ in our implementation.

\paragraph{MCMC for variable selection.}
Recall that  $\gamma \in \{0,1\}^p$ denotes the columns of the design matrix $X \in \mathbb{R}^{n\times p}$ that are included in the model. 
We identify $\gamma$ with the set $\{j : \gamma_j = 1\}$ of included variables.
Write $\gamma^{+j}$ and $\gamma^{-i}$ for the model $\gamma$ with, respectively, variable $j \notin \gamma$ added and variable $i \in \gamma$ deleted. 

We used the locally informed and thresholded sampler ``LIT-MH-2" of \cite{zhou2022dimension}.
This is comprised of add, delete and swap moves.
Variables to add or delete are drawn from:
\begin{align*}
    q_+(\gamma^{+j} \mid \gamma) &\propto p^{-2} \lor \frac{\pi(\gamma^{+j})}{\pi(\gamma)} \land p^{2} \enskip \text { for } j \notin \gamma, \\
    q_-(\gamma^{-i} \mid \gamma; e) &\propto p^{-2} \lor \frac{\pi(\gamma^{-i})}{\pi(\gamma)} \land p \enskip \text { for } i \in \gamma \setminus \{e\},
\end{align*}
where the optional argument $e$ denotes a variable that is excluded. 
(No variables are excluded when $e$ is omitted.)
Each iteration proposes by choosing one of the following moves at random
\begin{equation*}
\begin{aligned}
    \textup{add:} \quad & \gamma^{+j} \sim q_+(\cdot \mid \gamma), \\
    \textup{delete:} \quad & \gamma^{-i} \sim q_-(\cdot \mid \gamma), \\
    \textup{swap:} \quad & \gamma^{+j} \sim q_+(\cdot \mid \gamma), \enskip  \gamma^{+j-i} \sim q_-(\cdot \mid \gamma^{+j};\, j),
\end{aligned}
\end{equation*}
and accepting each move with its usual Metropolis--Hastings acceptance step.
Moves with no available candidates are rejected.
We followed \cite{zhou2022dimension} and used the default mixture probabilities $(\text{add}, \text{delete}, \text{swap})=(0.4, 0.4, 0.2)$.

For the coupling, we synchronized the respective add--delete--swap moves between chains.
Inspired by \citet[Section~5.4]{jacob2020unbiased}, for the addition moves $q_+$ we used maximal couplings with independent residuals, and similarly for the deletion moves $q_-$.
We then maximally coupled the acceptance steps.
The cost of the coupling was approximately $\cost(\bar P) = 2$ in our implementation.

\paragraph{Direct assignment Gibbs.}
We sampled from the DPMM using the direct assignment Gibbs sampler of \cite{maceachern1994estimating}, see also \citet[Algorithm~3]{neal2000markov}.
Let $z_i$ denote the cluster label of observation $i\in[[n]]$, and let $\Pi_{-i}$ denote the partition $\Pi$ with the observation $i$ removed.
The sampler proceeds by iterating for $i \in [[n]]$ the updates
\begin{equation*}
\mathbb{P}(z_i=c\mid \Pi_{-i},W_{1:n})
= \beta \cdot 
    \begin{cases}
    \frac{\alpha}{n-1+\alpha} \cdot 
    \mathcal{N}(W_i\mid \mu_0,\Sigma_0+\Sigma_1),
    & c\text{ is a new cluster},
    \\[8pt]
    \frac{|A_c|}{n-1+\alpha} \cdot 
    \mathcal{N}(W_i\mid \mu_c,\Sigma_c+\Sigma_1),
    & c\text{ is an existing cluster},
    \end{cases}
\end{equation*}
where, for any cluster $c$, $A_c$ denotes the set of observations, $\Sigma_c = \big(\Sigma_0^{-1}+n_c\Sigma_1^{-1}\big)^{-1}$ denotes the posterior covariance, and $\mu_c = \Sigma_c \cdot \big(\Sigma_0^{-1} \mu_0+ \Sigma_1^{-1}\sum_{j\in A_c}W_j\big)$ the posterior mean.

We followed \cite{nguyen2022many} and coupled the Gibbs conditionals by solving the corresponding discrete optimal transport problem exactly, using the Hamming distance between the adjacency matrices defined by the partitions as the ground cost.
Coalescence occurs when this distance is zero.
Key to its good performance is that this coupling operates directly in partition-space, and thus is unaffected by the label-switching problem.
We used the simplex implementation of \citeapp{bonneel2011displacement} to solve the optimal transport problem.
This coupling is relatively expensive; we estimated $\cost(\bar P) = 4.4$ in our setting.

\subsection{Asymptotic variance calculation}

The asymptotic variances were computed from independent, long chains.
For the probit regression (data augmentation Gibbs and MALA), $10$ chains  were used of $5 \times 10^6$ iterations each without burn-in, initialized from the Laplace approximation.
For Poisson regression (MH--SS), $10$ chains were used of $10^6$ iterations each after a burn-in of $10^4$, initialized from the Laplace approximation.
For variable selection (LIT-MH), $10$ chains were used of $10^6$ iterations each after a burn-in of $10^4$, initialized from the posterior mode.
For DPMM (direct assignment Gibbs), $20$ chains were used of $5 \times 10^5$ iterations each after a burn-in of $5 \times 10^3$, initialized from the Chinese Restaurant Process prior.

\subsection{Results}

Table~\ref{table:experiments_appendix} presents the results of the experiments in the main text;
JOA2020 refers to the tuning heuristic of \cite{jacob2020unbiased}, AJ2026 refers to that of \cite{atchade2026unbiased}, Stage 1 refers to the tuning method of Section~\ref{sec:tuning_procedure}, and Stage 2 refers to that of Section~\ref{sec:tuning_posthoc}.
The relative inefficiency was calculated using Monte Carlo estimates of the variance; we confirmed that truncation error was limited by checking against the proposed approximations of Section~\ref{sec:trunc-correction}. 

\begin{table}[htb]
    \centering
    \footnotesize
    \setlength{\tabcolsep}{3.5pt}
    \resizebox{\linewidth}{!}{%
    \begin{tabular}{lll cccc cccc}
        \toprule
        \textbf{Algorithm} & \textbf{Setting} & \textbf{Tuning} & \multicolumn{4}{c}{\textit{Dispersed initialization}} & \multicolumn{4}{c}{\textit{Point-mass initialization}} \\
        \cmidrule(lr){4-7} \cmidrule(lr){8-11}
         & & & $L$ & $B$ & $T$ & Rel.\ ineff. & $L$ & $B$ & $T$ & Rel.\ ineff. \\
        \midrule
        \multirow{4}{*}{MALA} & \multirow{4}{*}{Sonar} & JOA2020 & 1 & 542 & 2{,}710 & $[1.6, 5.7] \times 10^{2}$ & 1 & 271 & 1{,}355 & $[0.5, 1.3] \times 10^{3}$ \\
         &  & AJ2026 & 542 & 542 & 2{,}710 & $[1.26, 1.31]$ & 271 & 271 & 1{,}355 & $[1.46, 1.52]$ \\
         &  & Stage 1 & 562 & 562 & 3{,}857 & $[1.17, 1.21]$ & 613 & 613 & 4{,}166 & $[1.19, 1.23]$ \\
         &  & Stage 2 & 562 & 180 & 4{,}239 & $[1.08, 1.12]$ & 613 & 196 & 4{,}583 & $[1.11, 1.15]$ \\
        \midrule
        \multirow{4}{*}{Gibbs} & \multirow{4}{*}{Sonar} & JOA2020 & 1 & 1{,}259 & 6{,}295 & $[2.8, 7.6] \times 10^{4}$ & 1 & 152 & 760 & $[1.1, 2.5] \times 10^{4}$ \\
         &  & AJ2026 & 1{,}259 & 1{,}259 & 6{,}295 & $[1.41, 1.51]$ & 152 & 152 & 760 & $[1.8, 2.2] \times 10$ \\
         &  & Stage 1 & 2{,}309 & 2{,}309 & 15{,}710 & $[1.14, 1.19]$ & 2{,}347 & 2{,}347 & 16{,}129 & $[1.10, 1.14]$ \\
         &  & Stage 2 & 2{,}309 & 1{,}705 & 16{,}314 & $[1.13, 1.18]$ & 2{,}347 & 1{,}837 & 16{,}639 & $[1.09, 1.13]$ \\
        \midrule
        \multirow{4}{*}{MH-SS} & \multirow{4}{*}{Insurance} & JOA2020 & 1 & 80 & 400 & $[3.62, 6.78]$ & 1 & 37 & 185 & $[0.7, 1.5] \times 10$ \\
         &  & AJ2026 & 80 & 80 & 400 & $[1.24, 1.29]$ & 37 & 37 & 185 & $[1.50, 1.59]$ \\
         &  & Stage 1 & 82 & 82 & 575 & $[1.10, 1.14]$ & 86 & 86 & 601 & $[1.15, 1.19]$ \\
         &  & Stage 2 & 82 & 40 & 617 & $[1.06, 1.10]$ & 86 & 37 & 650 & $[1.10, 1.15]$ \\
        \midrule
        \multirow{4}{*}{LIT-MH} & \multirow{4}{*}{Protein} & JOA2020 & 1 & 1{,}240 & 6{,}200 & $[1.4, 2.5] \times 10^{3}$ & 1 & 17 & 85 & $[4.9, 6.5] \times 10^{2}$ \\
         &  & AJ2026 & 1{,}240 & 1{,}240 & 6{,}200 & $[1.28, 1.33]$ & 17 & 17 & 85 & $[1.3, 1.4] \times 10$ \\
         &  & Stage 1 & 1{,}144 & 1{,}144 & 8{,}164 & $[1.18, 1.23]$ & 656 & 656 & 3{,}918 & $[1.20, 1.25]$ \\
         &  & Stage 2 & 1{,}144 & 926 & 8{,}382 & $[1.17, 1.22]$ & 656 & 181 & 4{,}393 & $[1.14, 1.20]$ \\
        \midrule
        \multirow{4}{*}{Gibbs} & \multirow{4}{*}{DPMM} & JOA2020 & 1 & 191 & 955 & $[3.3, 6.6] \times 10^{4}$ & 1 & 77 & 385 & $[0.7, 1.4] \times 10^{5}$ \\
         &  & AJ2026 & 191 & 191 & 955 & $[5.13, 7.21]$ & 77 & 77 & 385 & $[7.8, 9.5] \times 10^{2}$ \\
         &  & Stage 1 & 216 & 216 & 1{,}962 & $[2.14, 2.65]$ & 215 & 215 & 2{,}777 & $[2.34, 2.88]$ \\
         &  & Stage 2 & 216 & 487 & 1{,}691 & $[1.43, 1.53]$ & 215 & 367 & 2{,}625 & $[1.26, 1.31]$ \\
        \bottomrule
    \end{tabular}%
    }
    \caption{Comparison of tuning methods in the real-data experiments, across multiple MCMC algorithms, models, and datasets.
    Inefficiency is relative to stationary MCMC, reported as an $80\%$ confidence interval.
    Except for the stage 2 tuning, which uses normal confidence intervals based on the delta method, all other confidence intervals are bootstrap intervals.
    For our second-stage tuning, the median values of $(B, T)$ across replicates are shown.
    }
    \label{table:experiments_appendix}
\end{table}

\clearpage
\bibliographystyleapp{abbrvnat-nourl}
\bibliographyapp{References}

\end{document}